%% file: main.tex
\documentclass[runningheads]{llncs}
\author{Mohammad Jaminur Islam \and SM Maksudul Alam \and Zhaowei Tan \and Michalis Faloutsos}

\authorrunning{M. J. Islam et al.}

\institute{University of California, Riverside, Riverside, CA, USA}
\input{000-mypackages}

\input{numbers_data}
\input{numbers_characterization}
\input{numbers_secondary}
\input{numbers_additions}
\input{numbers_paper}
\input{numbers_validation}
\input{numbers_vt_sample}
\input{numbers_section5_answers}
\begin{document}

\title{From seeds to leads: Identifying C2 servers through DNS expansion }
\titlerunning{From Seeds to Leads}

\maketitle
\input{sections/00-abstract}

\input{sections/01-introduction}
\input{sections/02-background}

\input{sections/03-overview}
\input{sections/04-data}
\input{sections/05-setup}

\input{sections/06-results}

\input{sections/07-discussion}

\input{sections/08-related}
\input{sections/09-conclusion}

\bibliographystyle{splncs04}
\bibliography{references}

\appendix
\renewcommand*{\theHsection}{appendix.\Alph{section}}
\input{sections/A-ethics}
\input{sections/B-cdn}
\input{sections/C-expansion-bounds}
\end{document}

%% file: 000-mypackages.tex
\PassOptionsToPackage{table}{xcolor}
\usepackage[T1]{fontenc}
\usepackage[colorinlistoftodos]{todonotes} 
\usepackage{algorithm}
\usepackage{algpseudocode}
\usepackage{subcaption}

\usepackage{xspace}
\usepackage{multirow}
\usepackage[table]{xcolor}
\usepackage{makecell}
\usepackage{colortbl}
\usepackage{listings}
\usepackage{graphicx}
\usepackage{amsmath}
\usepackage{fontawesome5}  
\usepackage{tabularx}
\usepackage{array}
\usepackage{booktabs}
\usepackage{float}
\usepackage{adjustbox}
\usepackage{tikz}
\usetikzlibrary{positioning,arrows.meta}
\usepackage{cite}
\PassOptionsToPackage{hyphens}{url}
\usepackage[hidelinks]{hyperref}

\definecolor{carnationpink}{rgb}{1.0, 0.65, 0.79}
\definecolor{cinnabar}{rgb}{0.89, 0.26, 0.2}
\definecolor{darkviolet}{rgb}{0.58, 0.0, 0.83}

\newcommand{\name}{DNSMiner\xspace}

\newcommand{\blockrank}{/24 ranking\xspace}
 
\newcommand{\leadrank}{LeadRank\xspace}

\newcommand{\domtoip}{domain-to-IP\xspace}
\newcommand{\ressolvedip}{resolved-IP\xspace}

\newcommand{\Tzero}{\ensuremath{T_0}\xspace}

\lstdefinelanguage{Prompt}{
  moredelim=**[is][\color{blue}]{**}{**},
}

\definecolor{dkgreen}{rgb}{0.3,0.6,0.2}
\definecolor{gray}{rgb}{0.5,0.5,0.5}
\definecolor{mauve}{rgb}{0.58,0,0.82}

\newif\ifdraft\draftfalse

\IfFileExists{ulem.sty}{\usepackage[normalem]{ulem}}{}
\providecommand{\sout}[1]{#1}  
\makeatletter
\newcommand{\jd@protect}{%
  \let\jd@origcite\cite
  \def\cite{\@ifnextchar[\jd@citeopt\jd@citeplain}%
  \let\jd@origref\ref
  \def\ref##1{\mbox{\jd@origref{##1}}}%
  \let\jd@origeqref\eqref
  \def\eqref##1{\mbox{\jd@origeqref{##1}}}%
  \def\jamidel##1{##1}\def\jamirevise##1{##1}\def\jami##1{}\def\zt##1{}\def\jaminote##1{}%
}
\def\jd@citeopt[#1]#2{\mbox{\jd@origcite[#1]{#2}}}
\def\jd@citeplain#1{\mbox{\jd@origcite{#1}}}
\makeatother
\usepackage{comment}

\ifdraft

\newcommand{\miok}[1]{ {\textcolor{blue}{MF:}} {\textcolor{dkgreen}{#1}}} 
\newcommand{\miii}[1]{{{\textcolor{blue}{[MF:} \textcolor{red}{#1]}}}}
\newcommand{\mim}[1]{{\textcolor{red}{[Mim:} \textcolor{blue}{#1]}}}  
\newcommand{\jami}[1]{{\textcolor{orange}{[JamiC:} \textcolor{purple}{#1]}}}
\newcommand{\jamirevise}[1]{{\textcolor{orange}{[Jamiok:} \textcolor{brown}{#1]}}}
\makeatletter
\DeclareRobustCommand{\jamidel}[1]{{\textcolor{red}{[JamiDel:} \textcolor{gray}{\jd@protect\sout{#1}}\textcolor{red}{]}}}  
\makeatother
\newcommand{\jaminote}[1]{{\textcolor{orange}{[Jami note: #1]}}}  

\newcommand{\zt}[1]{\textcolor{teal}{[Zhaowei: #1]}}

\newcommand{\mimok}[1]{{\textcolor{red}{[Mim:} \textcolor{mauve}{#1]}}}  
\else
\newcommand{\miii}[1]{}
\newcommand{\mim}[1]{} 
\newcommand{\jami}[1]{\ifhmode\ifdim\lastskip>0pt \ignorespaces\fi\fi}
\newcommand{\jamirevise}[1]{#1}
\newcommand{\jamidel}[1]{\ifhmode\ifdim\lastskip>0pt \ignorespaces\fi\fi}
\newcommand{\jaminote}[1]{\ifhmode\ifdim\lastskip>0pt \ignorespaces\fi\fi}
\excludecomment{jamidelblock}
\newcommand{\zt}[1]{\ifhmode\ifdim\lastskip>0pt \ignorespaces\fi\fi}
\newcommand{\miok}[1]{{#1}}

\newcommand{\mimok}[1]{{#1}}
\fi

\newcommand{\revupdates}[1]{{\color{blue} #1}}

\newcommand{\eatreminders}[1]{
   \renewcommand{\miii}[1]{}
   \renewcommand{\miok}[1]{##1}
   \renewcommand{\mim}[1]{}
   \renewcommand{\mimok}[1]{##1}
   \renewcommand{\vnote}[1]{}
   \renewcommand{\revupdates}[1]{##1}
   \renewcommand{\jami}[1]{\ifhmode\ifdim\lastskip>0pt \ignorespaces\fi\fi}
   \renewcommand{\jamirevise}[1]{##1}
   \renewcommand{\jamidel}[1]{\ifhmode\ifdim\lastskip>0pt \ignorespaces\fi\fi}
   \renewcommand{\jaminote}[1]{\ifhmode\ifdim\lastskip>0pt \ignorespaces\fi\fi}
   \renewcommand{\zt}[1]{\ifhmode\ifdim\lastskip>0pt \ignorespaces\fi\fi}
}
\newcounter{takeaway}

\definecolor{LightCyan}{rgb}{0.88,1,1}

\usepackage[most]{tcolorbox}

\usepackage{pdfrender}

\definecolor{ForestGreen}{rgb}{0.13, 0.55, 0.13}

%% file: numbers_data.tex
\newcommand{\numAUnionNonSeed}{88{,}073}  
\newcommand{\numAdnsIPs}{44{,}951}  
\newcommand{\numAdnsNonSeed}{42{,}385}  
\newcommand{\numAdnsSeedDomains}{59{,}699}  
\newcommand{\numAdnsSeedIPs}{2{,}566}  
\newcommand{\numBAlreadySeed}{29{,}443}  
\newcommand{\numBNonSeed}{6{,}795}  
\newcommand{\numBReachedIPs}{36{,}238}  
\newcommand{\numBSeedsWithDomain}{124{,}835}  
\newcommand{\numCTwoFamilyNames}{272}  
\newcommand{\numCandidates}{91{,}258}  
\newcommand{\numCdnEdgePct}{42.6\%}  
\newcommand{\numExpandedSeeds}{32{,}365}  
\newcommand{\numExpandedTotal}{123{,}623}  
\newcommand{\numPdnsAnsweredYearTwentyFive}{35\%}  
\newcommand{\numPdnsAnsweredYearTwentySix}{8\%}  
\newcommand{\numPdnsIPs}{62{,}514}  
\newcommand{\numPdnsNonSeed}{57{,}197}  
\newcommand{\numPdnsSeedDomains}{50{,}331}  
\newcommand{\numRevFrontEndThreshold}{4{,}920}  
\newcommand{\numRevFrontEnds}{875}  
\newcommand{\numRevListedCdn}{38{,}881}  
\newcommand{\numRevSinkholes}{51}  
\newcommand{\numSeedDomains}{254{,}624}  
\newcommand{\numSeedIPsLabelled}{173{,}571}  
\newcommand{\numWindowDropped}{150{,}946}  

%% file: numbers_characterization.tex
\newcommand{\chSeedTopFamilyName}{ClearFake} 
\newcommand{\chSeedSecondFamilyName}{Cobalt Strike} 
\newcommand{\chSeedThirdFamilyName}{MetaStealer} 
\newcommand{\chSeedTopThreeFamilyPct}{42.1} 
\newcommand{\chSeedTopTenAsPct}{27.9} 
\newcommand{\chCandAses}{3{,}349} 
\newcommand{\chUnlistedTopTenAsPct}{57.3} 
\newcommand{\chCandNoSeedBlockPct}{69.1} 
\newcommand{\chCandMultiFamilyPct}{5.8} 
\newcommand{\chCdnTopFamilyName}{ClearFake} 
\newcommand{\chCandAOnly}{46{,}713} 
\newcommand{\chCandBOnly}{1{,}712} 
\newcommand{\chCandBoth}{1{,}781} 

%% file: numbers_additions.tex
\newcommand{\raNoSeedBlockReports}{73} 
\newcommand{\raNoSeedBlockTopTwenty}{82.2} 
\newcommand{\raNoTopThreeReports}{77} 
\newcommand{\raNoTopThreeTopTwenty}{76.6} 
\newcommand{\raTopThreeReporterReports}{229} 
\newcommand{\raLeadFromCutoffMedian}{34} 
\newcommand{\raRouteAPerThousand}{1.80} 
\newcommand{\raRouteBothPerThousand}{6.54} 
\newcommand{\raFamiliesNamed}{53} 
\newcommand{\raTopFamilyName}{Remcos} 
\newcommand{\raSecondFamilyName}{AsyncRAT} 
\newcommand{\raPrecisionTopFive}{15.94} 
\newcommand{\raPrecisionAllCandidates}{1.98} 
\newcommand{\raWithoutSlashTopTwentyChange}{-10.5} 
\newcommand{\raWithoutNetworkTopTwentyChange}{-5.6} 
\newcommand{\raWithoutDomainCountsTopTwentyChange}{-1.3} 
\newcommand{\raWithoutRecencyTopTwentyChange}{-14.1} 
\newcommand{\raWithoutSeedAttributesTopTwentyChange}{-12.4} 
\newcommand{\raBoundsRegisteredCandidates}{50{,}206} 
\newcommand{\raBoundsRegisteredReports}{306} 
\newcommand{\raBoundsRegisteredTopTwenty}{85.3} 
\newcommand{\raBoundsWindowThirtyCandidates}{41{,}584} 
\newcommand{\raBoundsWindowThirtyReports}{272} 
\newcommand{\raBoundsWindowThirtyTopTwenty}{83.1} 
\newcommand{\raBoundsWindowOneEightyCandidates}{57{,}702} 
\newcommand{\raBoundsWindowOneEightyReports}{323} 
\newcommand{\raBoundsWindowOneEightyTopTwenty}{84.5} 
\newcommand{\raBoundsFanoutHalfCandidates}{49{,}474} 
\newcommand{\raBoundsFanoutHalfReports}{303} 
\newcommand{\raBoundsFanoutHalfTopTwenty}{82.2} 
\newcommand{\raBoundsFanoutDoubleCandidates}{51{,}131} 
\newcommand{\raBoundsFanoutDoubleReports}{309} 
\newcommand{\raBoundsFanoutDoubleTopTwenty}{80.9} 
\newcommand{\raBoundsFrontEndHalfCandidates}{49{,}828} 
\newcommand{\raBoundsFrontEndHalfReports}{306} 
\newcommand{\raBoundsFrontEndHalfTopTwenty}{85.6} 
\newcommand{\raBoundsFrontEndDoubleCandidates}{50{,}794} 
\newcommand{\raBoundsFrontEndDoubleReports}{308} 
\newcommand{\raBoundsFrontEndDoubleTopTwenty}{84.1} 
\newcommand{\raBoundsTopTwentyLowest}{80.9} 
\newcommand{\raBoundsTopTwentyHighest}{85.6} 
\newcommand{\raFittingNoiseAuc}{0.884} 
\newcommand{\raSecondRoundAddresses}{43{,}371} 
\newcommand{\raPageRankAuc}{0.670} 
\newcommand{\raAsPriorAuc}{0.709} 
\newcommand{\raCaseAddress}{172.111.169.x} 
\newcommand{\raCaseRank}{2} 
\newcommand{\raCaseCandidates}{48{,}013} 
\newcommand{\raCaseNetwork}{M247 (AS9009)} 
\newcommand{\raCaseFamily}{Remcos} 
\newcommand{\raCaseSeedsInBlock}{14} 
\newcommand{\raCaseSeedFirstReported}{March 7, 2025} 
\newcommand{\raCaseFirstLink}{June 24, 2026} 
\newcommand{\raCaseReported}{July 7, 2026} 

%% file: numbers_paper.tex
\newcommand{\numAsOfRemoved}{1{,}245}            

\newcommand{\numTopFiveTzero}{2{,}510}           
\newcommand{\numTopFifthTzero}{10{,}041}         

\newcommand{\numPooledModelBottomHalf}{3.9}      
\newcommand{\numPooledDensityBottomHalf}{18.0}   

\newcommand{\numListedShareLowest}{0.13}         
\newcommand{\numListedShareHighest}{0.58}        

\newcommand{\mcLambdaMartAuc}{0.889}

\newcommand{\mcLambdaMartTopTwenty}{83.3}

\newcommand{\mcLogisticAuc}{0.860}

\newcommand{\mcLogisticTopTwenty}{81.0}



%% file: numbers_validation.tex
\newcommand{\vrTzeroCandidates}{50,206}  
\newcommand{\vrTrainingRows}{225,953}  
\newcommand{\vrTrainingPositives}{614}  
\newcommand{\vrTrainingDates}{8}  
\newcommand{\vrRecencyCostBacktestLowest}{0.029}  
\newcommand{\vrRecencyCostBacktestHighest}{0.073}  
\newcommand{\vrRecencyCostTzero}{0.011}  
\newcommand{\vrPooledDrawnPerBand}{1,000}  
\newcommand{\vrDrawnAddresses}{3,500}  
\newcommand{\vrKnownCTwoAddresses}{346}  
\newcommand{\vrPopularAddresses}{300}  
\newcommand{\vrEngineCountResponses}{10,139}  
\newcommand{\vrEngineCountDisagree}{3}  
\newcommand{\vrStaleAddresses}{136}  
\newcommand{\vrStaleMaxDays}{27}  
\newcommand{\vrStaleFamilyChanged}{0}  
\newcommand{\vrStaleEngineChanged}{1}  
\newcommand{\vrFirstModelListings}{107}  
\newcommand{\vrFirstModelAuc}{0.90}  
\newcommand{\vrFirstModelAucLow}{0.87}  
\newcommand{\vrFirstModelAucHigh}{0.93}  
\newcommand{\vrFirstModelTopFive}{49}  
\newcommand{\vrFirstModelTopTwenty}{89}  
\newcommand{\vrFirstModelTopTwentyLow}{82}  
\newcommand{\vrFirstModelTopTwentyHigh}{95}  
\newcommand{\vrFirstDnsOnlyTopTwenty}{73}  
\newcommand{\vrFirstDensityTopTwenty}{67}  
\newcommand{\vrSecondModelListings}{43}  
\newcommand{\vrSecondModelAuc}{0.90}  
\newcommand{\vrSecondModelAucLow}{0.87}  
\newcommand{\vrSecondModelAucHigh}{0.93}  
\newcommand{\vrSecondModelTopFive}{37}  
\newcommand{\vrSecondModelTopTwenty}{93}  
\newcommand{\vrSecondModelTopTwentyLow}{85}  
\newcommand{\vrSecondModelTopTwentyHigh}{100}  
\newcommand{\vrSecondDnsOnlyTopTwenty}{72}  
\newcommand{\vrSecondDensityTopTwenty}{70}  
\newcommand{\vrThirdModelListings}{56}  
\newcommand{\vrThirdModelAuc}{0.85}  
\newcommand{\vrThirdModelAucLow}{0.81}  
\newcommand{\vrThirdModelAucHigh}{0.90}  
\newcommand{\vrThirdModelTopFive}{34}  
\newcommand{\vrThirdModelTopTwenty}{73}  
\newcommand{\vrThirdModelTopTwentyLow}{59}  
\newcommand{\vrThirdModelTopTwentyHigh}{86}  
\newcommand{\vrThirdDnsOnlyTopTwenty}{66}  
\newcommand{\vrThirdDensityTopTwenty}{46}  
\newcommand{\vrFourthModelListings}{100}  
\newcommand{\vrFourthModelAuc}{0.88}  
\newcommand{\vrFourthModelAucLow}{0.85}  
\newcommand{\vrFourthModelAucHigh}{0.91}  
\newcommand{\vrFourthModelTopFive}{36}  
\newcommand{\vrFourthModelTopTwenty}{85}  
\newcommand{\vrFourthModelTopTwentyLow}{77}  
\newcommand{\vrFourthModelTopTwentyHigh}{91}  
\newcommand{\vrFourthDnsOnlyTopTwenty}{50}  
\newcommand{\vrFourthDensityTopTwenty}{54}  
\newcommand{\vrSeenModelListings}{40}  
\newcommand{\vrSeenModelAuc}{0.89}  
\newcommand{\vrSeenModelAucLow}{0.83}  
\newcommand{\vrSeenModelAucHigh}{0.93}  
\newcommand{\vrSeenModelTopFive}{40}  
\newcommand{\vrSeenModelTopTwenty}{92}  
\newcommand{\vrSeenModelTopTwentyLow}{82}  
\newcommand{\vrSeenModelTopTwentyHigh}{100}  
\newcommand{\vrSeenDnsOnlyTopTwenty}{42}  
\newcommand{\vrSeenDensityTopTwenty}{75}  
\newcommand{\vrPooledModelListings}{306}  
\newcommand{\vrPooledModelAuc}{0.89}  
\newcommand{\vrPooledModelAucLow}{0.87}  
\newcommand{\vrPooledModelAucHigh}{0.90}  
\newcommand{\vrPooledModelTopFive}{40}  
\newcommand{\vrPooledModelTopTwenty}{85}  
\newcommand{\vrPooledModelTopTwentyLow}{80}  
\newcommand{\vrPooledModelTopTwentyHigh}{89}  
\newcommand{\vrPooledDnsOnlyTopTwenty}{64}  
\newcommand{\vrPooledDensityTopTwenty}{59}  
\newcommand{\vrPooledVsDensityTopTwenty}{+25.8}  
\newcommand{\vrPooledVsDensityTopTwentyLow}{+18.6}  
\newcommand{\vrPooledVsDensityTopTwentyHigh}{+33.4}  
\newcommand{\vrFamilyTopRate}{36.4}  
\newcommand{\vrFamilyBottomRate}{16.0}  
\newcommand{\vrFamilyDifference}{20.4}  
\newcommand{\vrFamilyDifferenceLow}{13.4}  
\newcommand{\vrFamilyDifferenceHigh}{27.2}  
\newcommand{\vrEngineTopRate}{44.2}  
\newcommand{\vrEngineBottomRate}{11.8}  
\newcommand{\vrKnownFamilyRate}{43.2}  
\newcommand{\vrKnownFamilyLow}{35.5}  
\newcommand{\vrKnownFamilyHigh}{51.3}  
\newcommand{\vrKnownFamilyKnown}{148}  
\newcommand{\vrKnownFamilyBeforeRate}{38.5}  
\newcommand{\vrKnownEngineRate}{85.3}  
\newcommand{\vrKnownEngineLow}{81.1}  
\newcommand{\vrKnownEngineHigh}{88.6}  
\newcommand{\vrPopularFamilyRate}{2.4}  
\newcommand{\vrPopularFamilyLow}{1.2}  
\newcommand{\vrPopularFamilyHigh}{4.8}  
\newcommand{\vrPopularFamilyKnown}{294}  
\newcommand{\vrPopularEngineRate}{0.7}  
\newcommand{\vrPopularEngineLow}{0.2}  
\newcommand{\vrPopularEngineHigh}{2.4}  
\newcommand{\vrReplicationFamilyTopRate}{33.4}  
\newcommand{\vrReplicationFamilyBottomRate}{16.5}  
\newcommand{\vrReplicationFamilyDifference}{16.9}  
\newcommand{\vrReplicationFamilyDifferenceLow}{10.1}  
\newcommand{\vrReplicationFamilyDifferenceHigh}{23.6}  
\newcommand{\vrReplicationEngineTopRate}{45.0}  
\newcommand{\vrReplicationEngineBottomRate}{8.0}  
\newcommand{\vrPooledFamilyTopRate}{34.9}  
\newcommand{\vrPooledFamilyTopLow}{31.1}  
\newcommand{\vrPooledFamilyTopHigh}{38.9}  
\newcommand{\vrPooledFamilyTopReusedShare}{71.6}  
\newcommand{\vrPooledFamilyBandTwoRate}{27.6}  
\newcommand{\vrPooledFamilyBandTwoLow}{24.1}  
\newcommand{\vrPooledFamilyBandTwoHigh}{31.4}  
\newcommand{\vrPooledFamilyBandThreeRate}{23.3}  
\newcommand{\vrPooledFamilyBandThreeLow}{19.9}  
\newcommand{\vrPooledFamilyBandThreeHigh}{27.0}  
\newcommand{\vrPooledFamilyBandThreeKnown}{546}  
\newcommand{\vrPooledFamilyBandFourRate}{19.6}  
\newcommand{\vrPooledFamilyBandFourLow}{16.5}  
\newcommand{\vrPooledFamilyBandFourHigh}{23.1}  
\newcommand{\vrPooledFamilyBandFiveRate}{14.2}  
\newcommand{\vrPooledFamilyBandFiveLow}{11.6}  
\newcommand{\vrPooledFamilyBandFiveHigh}{17.3}  
\newcommand{\vrPooledFamilyBandSixRate}{11.4}  
\newcommand{\vrPooledFamilyBandSixLow}{9.1}  
\newcommand{\vrPooledFamilyBandSixHigh}{14.1}  
\newcommand{\vrPooledFamilyBottomRate}{16.3}  
\newcommand{\vrPooledFamilyBottomLow}{13.6}  
\newcommand{\vrPooledFamilyBottomHigh}{19.3}  
\newcommand{\vrPooledFamilyBottomKnown}{645}  
\newcommand{\vrPooledFamilyBottomReusedShare}{10.1}  
\newcommand{\vrPooledFamilyAllCandidates}{18.1}  
\newcommand{\vrPooledFamilyTrendZ}{-11.0}  
\newcommand{\vrPooledEngineTopRate}{44.6}  
\newcommand{\vrPooledEngineTopLow}{41.5}  
\newcommand{\vrPooledEngineTopHigh}{47.7}  
\newcommand{\vrPooledEngineBandTwoRate}{37.9}  
\newcommand{\vrPooledEngineBandTwoLow}{34.9}  
\newcommand{\vrPooledEngineBandTwoHigh}{40.9}  
\newcommand{\vrPooledEngineBandThreeRate}{29.9}  
\newcommand{\vrPooledEngineBandThreeLow}{27.2}  
\newcommand{\vrPooledEngineBandThreeHigh}{32.8}  
\newcommand{\vrPooledEngineBandFourRate}{25.2}  
\newcommand{\vrPooledEngineBandFourLow}{22.6}  
\newcommand{\vrPooledEngineBandFourHigh}{28.0}  
\newcommand{\vrPooledEngineBandFiveRate}{18.8}  
\newcommand{\vrPooledEngineBandFiveLow}{16.5}  
\newcommand{\vrPooledEngineBandFiveHigh}{21.3}  
\newcommand{\vrPooledEngineBandSixRate}{14.4}  
\newcommand{\vrPooledEngineBandSixLow}{12.4}  
\newcommand{\vrPooledEngineBandSixHigh}{16.7}  
\newcommand{\vrPooledEngineBottomRate}{9.9}  
\newcommand{\vrPooledEngineBottomLow}{8.2}  
\newcommand{\vrPooledEngineBottomHigh}{11.9}  
\newcommand{\vrPooledEngineAllCandidates}{17.9}  
\newcommand{\vrPooledEngineTrendZ}{-22.2}  

%% file: numbers_vt_sample.tex
\newcommand{\vsTopCandidates}{2{,}494}  
\newcommand{\vsTopAddresses}{1{,}000}  
\newcommand{\vsTopQueried}{162}  
\newcommand{\vsBandTwoCandidates}{2{,}498}  
\newcommand{\vsBandTwoAddresses}{1{,}000}  
\newcommand{\vsBandThreeCandidates}{5{,}012}  
\newcommand{\vsBandThreeAddresses}{1{,}000}  
\newcommand{\vsBandFourCandidates}{5{,}019}  
\newcommand{\vsBandFourAddresses}{1{,}000}  
\newcommand{\vsBandFiveCandidates}{5{,}021}  
\newcommand{\vsBandFiveAddresses}{1{,}000}  
\newcommand{\vsBandSixCandidates}{5{,}021}  
\newcommand{\vsBandSixAddresses}{1{,}000}  
\newcommand{\vsBottomCandidates}{25{,}101}  
\newcommand{\vsBottomAddresses}{1{,}000}  
\newcommand{\vsBottomQueried}{590}  
\newcommand{\vsAllDrawnCandidates}{50{,}166}  
\newcommand{\vsAllDrawnAddresses}{7{,}000}  
\newcommand{\vsAllDrawnFullHeld}{1{,}281}  
\newcommand{\vsAllDrawnCountHeld}{2{,}833}  
\newcommand{\vsAllDrawnQueried}{2{,}885}  
\newcommand{\vsAllDrawnFamilyJudged}{4{,}102}  
\newcommand{\vsAllDrawnFamilyUnknown}{64}  
\newcommand{\vsQueriedReplicationFamilyDifferenceLow}{-1.5}  
\newcommand{\vsQueriedReplicationFamilyDifferenceHigh}{17.9}  
\newcommand{\vsOutsidePooledFamilyDifference}{12.3}  
\newcommand{\vsOutsidePooledFamilyDifferenceLow}{7.3}  
\newcommand{\vsOutsidePooledFamilyDifferenceHigh}{17.3}  
\newcommand{\vsQueriedPooledFamilyDifference}{9.8}  
\newcommand{\vsQueriedPooledFamilyDifferenceLow}{2.9}  
\newcommand{\vsQueriedPooledFamilyDifferenceHigh}{17.5}  
\newcommand{\vsQueriedPooledFamilyTopKnown}{162}  
\newcommand{\vsEarliestReusedLookup}{3 April 2026}  
\newcommand{\vsLatestReusedLookup}{5 November 2026}  
\newcommand{\vsFirstStudyLookup}{6 November 2026}  
\newcommand{\vsLastStudyLookup}{9 November 2026}  

%% file: numbers_section5_answers.tex
\newcommand{\mqFirstRunListings}{367}  
\newcommand{\mqFirstRunTopTwenty}{78.5}  
\newcommand{\mqFirstRunSlashTopTwenty}{58.9}  
\newcommand{\mqPtrFirstLookup}{22 May 2026}  
\newcommand{\mqPtrLastLookup}{25 August 2026}  
\newcommand{\mqReverseLookupFirstMonth}{March 2026}  
\newcommand{\mqReverseLookupLastMonth}{September 2026}  
\newcommand{\mqReverseLookupListings}{52}  
\newcommand{\mqReverseOnlyListings}{9}  
\newcommand{\mqSeedCoverageLater}{45.5}  
\newcommand{\mqSeedCoverageNotLater}{47.5}  
\newcommand{\mqStopValidationShare}{10}  
\newcommand{\mqStopTreesLow}{78}  
\newcommand{\mqStopTreesHigh}{159}  
\newcommand{\mqStopSharedLow}{90}  
\newcommand{\mqStopSharedHigh}{97}  
\newcommand{\mqListedBlocks}{237}  
\newcommand{\mqRepeatedBlocks}{22}  
\newcommand{\mqJointTopTwentyLow}{80.3}  
\newcommand{\mqJointTopTwentyHigh}{89.5}  

%% file: sections/00-abstract.tex
\begin{abstract}
The overarching problem that we address is how we can identify the IP addresses of command-and-control (C2) servers of botnets. Identifying C2 servers is an important step toward defending against botnets.
The motivating insight is that botnets often use domain-lookup (DNS queries) to point bots to C2 servers.
Although known, this method has not been fully explored in identifying C2 servers.
Our contribution is a systematic evaluation of domain-expansion, which we call \name, namely using domain lookup in an exhaustive and recursive way to maximize the number of C2 servers.
First, we collect and combine most known C2 server information including both malicious domains and IP addresses. Second, we develop a systematic approach to explore malicious domains and we identify the associated IP addresses using both active DNS-lookup querying  and historical information. The method has dual capability by going from: (a) reported domains to associated IP addresses, and (b) from reported IP addresses to malicious domains, which are then explored further recursively. Third, we develop a \jamirevise{ranking approach}, 
\jami{Removing the \leadrank for making \name the main talking point}
that provides our confidence for each identified C2 server. 
\jamirevise{Our ranking approach} combines two families of features: (a) DNS-lookup level information over time, and (b) network level information of the suspicious IP address, including the reputation of its subnetwork.
Our collection phase yields
\numSeedDomains{} malicious domains and \numSeedIPsLabelled{} IP addresses. 
Our expansion method  identifies \numExpandedTotal{} IP addresses, with \numCandidates{} previously unreported by any threat feed, which, after filtering, we obtain   \vrTzeroCandidates{} unreported IP addresses as likely C2 servers.
\miok{
Finally, we  provide evidence that our identification and confidence-based prioritization are accurate and effective.
} 
Overall, our work is an exhaustive and large-scale approach to fully explore the information from DNS-lookups of malicious domains.

\end{abstract}

%% file: sections/01-introduction.tex
\section{Introduction}
\label{sec:intro}

Identifying the IP addresses of command-and-control (C2) servers is an important step toward detecting and mitigating botnets. Botnets rely on C2 servers to manage infected hosts.
Once a C2 IP address is identified, defenders can blacklist the address, identify infected hosts communicating with the server, and support takedown efforts.
Public threat-intelligence feeds are the main source of C2 addresses for most defenders, but they list only part of the infrastructure~\cite{li2019tealeaves,griffioen2020quality}. A database that combines feeds with malware analysis found that the feeds alone name about a quarter of its C2 servers~\cite{c2store}, and the gap is widest for servers that bots reach through a domain name: in a study of IoT malware, vendors had not flagged 58\% of such servers on the day they were found, against 13\% of those reached by a hard-coded address~\cite{davanian2022malnet}.

Many botnets use {\bf domain-based C2 addressing} to connect a newly infected bot to its C2 server. 
In this method, the botnet operator provides a domain name instead of a C2 server address. A newly-formed  bot resolves the domain name to obtain the address of its C2 server. This indirection enables the botnet operator to change C2 servers dynamically without having to change the domain  name~\cite{rahbarinia2015segugio,karbab2018togather}. 
This way, even if we analyze the malware binary, we can only find the domain name, while the address of the C2 server is protected. 
Furthermore, even if a security analyst looks up the domain, the resolution could: (a) fail to point \mimok{to} the C2 server, if the look up is at later time, or (b) point to only one of the many IP addresses used.
We  use the term {\bf malicious} to refer to domains and IP addresses that engage in this behavior.
We use the term {\bf \ressolvedip} 
to refer to the IP that is obtained by a domain look up.

\noindent\textbf{Problem:}
The question that drives this work is: 
\textit{how can we fully explore domain-based C2 addressing to find new C2 servers?}
We want to capitalize on a perceived opportunity:
although malicious domains are reported, they are not  explored fully.
We elaborate on the framing of our work.
The input is the set of malicious domain names and IP addresses. The desired output is a set of candidate addresses, ordered by how likely each is to be a C2 server. Addressing this involves several challenges.

\noindent 
{\it a. Exhaustive \domtoip linking.} We want to find all the malicious \domtoip connections. This is not trivial given the fact that we only start with a subset of the malicious domains, and hackers can change the \domtoip lookup dynamically.

\noindent 
{\it b. Recursive IP-to-domain and domain-to-IP resolution.} We want to investigate the number of times that we should iterate the expansion, since from a malicious IP, we can find malicious domains, which can point to malicious IPs and so on.

\noindent 
{\it c. Noisy and dynamic operation.} We need to carefully evaluate identified C2 servers in order to reduce false positives. A key \mimok{difficulty} is that CDN networks can host temporarily servers and malware but these networks and their IP addresses are not inherently malicious and they can be associated with non-malicious entities as well.
The dynamic nature of domain-to-IP connections exacerbates the problem.

{\bf Previous work:}
To our knowledge, no prior work 
addresses the problem in the scope and scale that we frame it here. 
Most previous efforts lack in at least one of the following features: (a) exhaustiveness of data used as seeds,  (b) scale in terms of number of domains used,
(c)  recursiveness in terms of going from domain to IP and back to domain again, and  (d) estimating our confidence for a suspicious IP address.
Prior work can be grouped into  three main categories.
First, some efforts start from known malicious domains and follow their DNS records to identify malicious  infrastructure or uncover additional malicious domains~\cite{nadji2013beheading,deniz2025mantis,spring2013expansion,karbab2018togather}.
Second, some efforts focus on identifying malicious domains  using DNS resolution history and query behavior~\cite{antonakakis2010notos,bilge2014exposure,rahbarinia2015segugio,manadhata2014graph}, but use a broader definition of malicious domains (e.g. phishing sites). 
Third, several efforts use network-level data to identify  malicious IP addresses using active probing, malware traffic analysis, and IP-neighborhood information~\cite{xu2014autoprobe,durumeric2015censys,jarm,davanian2022malnet,lever2017lustrum,collins2007uncleanliness,moura2014badneighborhoods}.
 We discuss how our approach differs from prior work in \S\ref{sec:related}.

\input{figures/fig_overview}

{\bf Contributions.}
We propose \name, a systematic approach that uses DNS lookup information to discover and prioritize 
candidate C2 servers addresses. 
The prioritization is based on our confidence that an identified address is indeed a C2 server, which could be useful for security practitioners.
Our method takes as input malicious domains and IP addresses and leverages both active DNS querying and archival information. 
Our approach consists of three main components.

\noindent
{\it a. Seeding: Extensive data collection.} We collect and combine reported C2 domains and IP addresses from public threat feeds and use both as seeds, including reports that name only an IP address. We keep the date of each report, which later bounds the expansion in time (\S\ref{sec:data}).


\noindent
{\it b. Expanding: DNS-based C2 discovery.} We expand the initial dataset  through our own active DNS queries and archival DNS records. Note that we consider both malicious domains and malicious IP addresses and explore them recursively: from malicious domain to IP, and from malicious IP to domain (\S\ref{sec:dns}). 

\noindent
{\it c. Prioritizing: Confidence score estimation.} We develop 
an ML-based method to rank C2 servers based on our confidence score. The score combines both: (a) DNS-lookup information and (b) network-level information, such as the reputation of the neighborhood to increase the accuracy of the estimation. (\S\ref{sec:setup})

We also note that, validating the detection of previously unreported C2 servers is an inherent challenge. We discuss how we work around this issue (\S\ref{sec:evalsetup}).


Our key results can be summarized in the following points and are visually captured in figure~\ref{fig:overview}.
 


\noindent
{\bf a. Conducting a large-scale data collection.} We collect and combine data from three types of sources: (a) five public threat feeds providing 
254,624 domains and 173,571 IP addresses, (b) three archives of DNS-lookup data  yielding 102.2 million historical DNS records, and (c) our own active DNS queries with 8.4 million lookups that return 1.6 million A records. This extensive and massive data collection is an engineering contribution, which can help further research in this space.



\noindent
{\bf b. Identifying a large number of C2 server candidates.}
Our expansion method  identifies \numExpandedTotal{} IP addresses, with \numCandidates{} previously unreported by any of the threat feeds. We finally obtain   \vrTzeroCandidates{} unreported IP addresses as likely C2 servers, after filtering as we describe later (\S\ref{sec:expansion}).

\noindent
{\bf c. Validating and  prioritizing C2 candidates.}
Given the lack of a benchmark, we provide evidence that our approach is effective using several explorations.
\miok{
In one such exploration,  we use a query mechanism from VirusTotal as an independent third party. \jamirevise{From} a sample of 7K unreported C2 candidates, we \jamirevise{estimate} that VirusTotal \jamirevise{has recorded, in its sandbox, a malware program of a known C2 family contacting} 18\% of \jamirevise{our candidates}.
Furthermore, if we look at the candidates in the top 5\% of our ranking this \jamirevise{percentage} increases to 35\%.
\jamirevise{Such a contact is observed evidence that an address is used for C2, which supports our identification.}
Note that absence of evidence of guilt does not imply innocence, especially if we consider the documented delays and incompleteness of threat feeds and security databases. In fact, we argue that this shows that the problem is challenging and far from solved, and new efforts, like ours, are needed.
\jamirevise{In another exploration, we test our prioritization at four past dates against the C2 servers that a threat feed reported afterwards.}
In \S \ref{sec:results}, we present our validation efforts in depth.
}
\miii{The above could be shrunk, or some text moved to Results} \jami{Sure professor, I am waiting for the section 6 to be finalized first. I will take care of this last part }

{\it Perspective and artifact sharing.} 
We will share openly our datasets and tools, which our group has done in the past with several tools and online platforms (withheld for anonymity).
Overall, we see our work as a building block that can enhance the ability of the community to detect C2 servers and, ultimately, defend against botnets.

%% file: figures/fig_overview.tex
\begin{figure}[t]
\centering
\begin{tikzpicture}[x=1cm,y=1cm,font=\footnotesize,
  lab/.style={align=center, inner sep=1pt},
  cut/.style={font=\scriptsize, align=center, text=black!70, inner sep=1pt},
  arr/.style={-{Latex[length=1.6mm]}, draw=black!60, thick}]
  \node[draw=black!45, rounded corners=2pt, fill=black!5, minimum width=1.9cm, minimum height=1.9cm, align=center]
    (seeds) at (0.95,0) {\textbf{Seeds}\\[1pt]\numSeedDomains\\domains\\[1pt]\numSeedIPsLabelled\\IPs};
  \fill[blue!12] (2.30,0.95) -- (5.40,0.80) -- (5.40,-0.80) -- (2.30,-0.95) -- cycle;
  \fill[blue!22] (5.40,0.80) -- (8.50,0.65) -- (8.50,-0.65) -- (5.40,-0.80) -- cycle;
  \fill[blue!34] (8.50,0.65) -- (12.0,0.55) -- (12.0,-0.55) -- (8.50,-0.65) -- cycle;
  \draw[arr] (seeds.east) -- (2.30,0);
  \node[lab] at (3.85,0) {\textbf{\numExpandedTotal}\\addresses reached\\through DNS};
  \node[lab] at (6.95,0) {\textbf{\numCandidates}\\unlisted\\addresses};
  \node[lab] at (10.25,0) {\textbf{\vrTzeroCandidates}\\candidates};
  \node[cut, anchor=north] at (6.95,-1.02) {$-$\numExpandedSeeds{} already\\seed IPs};
  \node[cut, anchor=north] at (10.25,-1.02) {$-$\numRevListedCdn{} CDN edges\\$-$\numRevFrontEnds{} front ends, $-$\numRevSinkholes{} sinkholes\\$-$\numAsOfRemoved{} by the time rules};





\end{tikzpicture}
\caption{From seeds to ranked C2 server candidates. The funnel shows how DNS expansion and filtering turn the seeds into \vrTzeroCandidates{} candidates with an associated confidence score. 
}
\label{fig:overview}
\vspace{-3mm}
\end{figure}
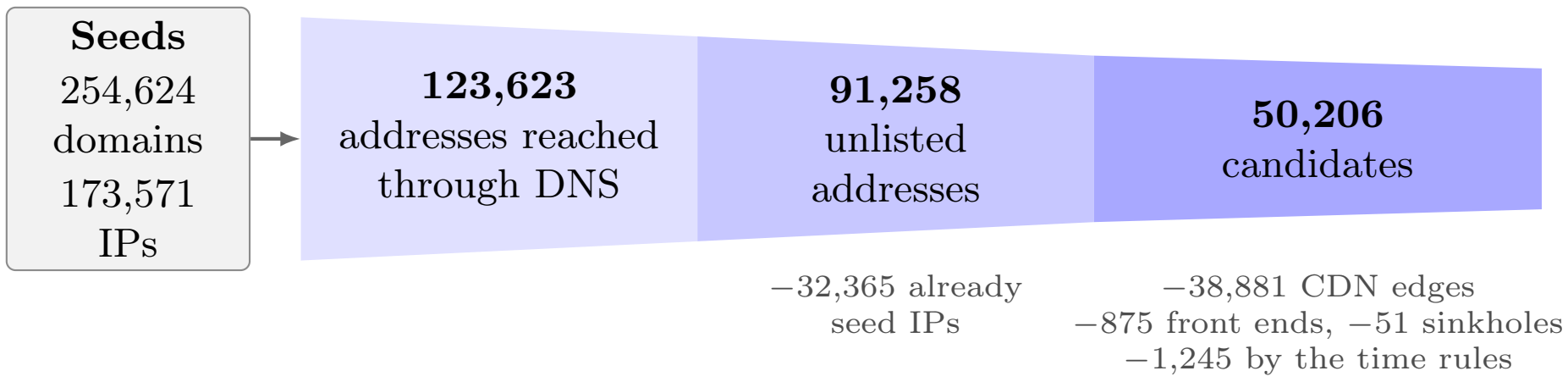

%% file: sections/02-background.tex
\section{Background}
\label{sec:background}


{\em Botnets and C2 servers.}
A botnet is a set of infected machines, called bots, that a botnet operator controls through one or more C2 servers, which are also infected machines. To connect with its C2 server, a bot uses an IP address or a domain name, that are typically embedded or are generated with a Domain Generation Algorithms (DGA).
Here, we are interested in the domain-centric approach, which we refer to as domain-based C2 addressing~\cite{bilge2014exposure,rahbarinia2015segugio}.

{\em DNS resolution and their archives.}
A domain lookup (a.k.a. domain or DNS resolution) is a DNS query that returns the IP addresses to which a domain points at the time of the query~\cite{vanrijswijk2016openintel}.
There are several archives that keep historical DNS records collected through passive observation, which are commonly referred to as {\bf passive DNS} databases.
Often these archives report  the first and the last date on which a resolved IP address was associated with a domain name~\cite{weimer2005pdns}. One can search an archive by a domain name or an IP address. 

Using a passive DNS archives for the purposes of detecting malicious IPs requires some careful consideration.
First, Content Delivery Networks (CDNs) can complicate this archival  information. An IP address of a CDN network  could  be linked with many domains over time~\cite{deniz2025mantis}. 
Second, sinkholes are a second complication. A \emph{sinkhole} is a server that counter-bot operations set up to monitor bots. In more detail, such operations  identify and take over a malicious domain, and they point the domain to the sinkhole~\cite{alowaisheq2019takedowns}. 
A sinkhole IP address could therefore be linked with one or more malicious domains, and appears as a C2 server.

{\em Threat feeds and their limitations.}
A threat feed is a public list of malicious domains and IP addresses. Security researchers and  companies update these lists as they discover new malicious domain and IP address. Each such entry, which we call a \emph{record}, \miii{"report" sounds odd, isn't it an entry or a record better?} \jami{fixed} gives the domain or IP address, the date, and usually the malware family. Threat feeds have two limitations, which have been documented~\cite{c2store,bouwman2020cup,griffioen2020quality}.  First, a feed is  most likely incomplete: its completeness relies on the comprehensiveness of its contributing processes. Second, a feed may not have the latest information. For example, 
examining six popular threat feeds, each one
 reports less than 12\% of the new C2 servers even after 10 days since they were first identified by security researchers~\cite{c2store}. 


{\em VirusTotal.}
VirusTotal is an online platform that offers many security services and datasets~\cite{virustotalapi}. For an IP address, VirusTotal provides two kinds of information: (a) the security assessment of many security engines on the IP address and 
(b) related artifacts, such as the malware binary that engaged with the IP address, in the case when VirusTotal used the binary to actively probe the IP address.
When VirusTotal flags an IP address as malicious, the IP address is probably malicious. However, when VirusTotal does not flag an IP address, the IP address is not \mimok{necessarily} benign~\cite{zhu2020label}: VirusTotal may have not probed the address with the right approach.

Given the lack of an established benchmark, we use VirusTotal to evaluate our approach (\S\ref{sec:labels}). As a result, we have excluded VirusTotal from our data collection and our training.


%% file: sections/03-overview.tex
\section{Overview of \name}
\label{sec:overview}
In this section, we state the problem and our observation, which inspired this work. We then present the three steps of our approach.

\noindent\textbf{Missing C2 Records.}
Defenders learn the addresses of C2 servers mainly from public threat-intelligence feeds, which we call \emph{threat feeds}. Each \emph{report} in a threat feed labels a domain or one IP address as C2, and we write \emph{address} for an IPv4 address.
A feed can report only what someone has observed, and domain-based C2 addressing limits what can be observed.
Concretely, a C2 domain resolves to several addresses over its lifetime as the botnet operator can point the domain to a new address at any time, while the feeds report only some of them, which \mimok{were resolved} from the domain at one moment.
A report of a C2 address is limited in a similar way. It names neither the domains that resolved to the address nor the other addresses of those domains. In a study of IoT malware, security vendors had not flagged most of the C2 servers that bots reached through a domain on the day the servers were found~\cite{davanian2022malnet}.

\noindent\textbf{Our insight.} We note many of these missing addresses can be recovered from DNS records.
Passive-DNS archives keep dated records of which domain resolved to which address.
In addition to these historical records, we actively query the reported domains on multiple dates and record the addresses they resolve to, each with the date of the query.
Starting from a reported domain, these records give the other addresses that the domain resolved to. Starting from a reported address, they give the domains that resolved to it and, through these domains, further addresses.


\noindent\textbf{Our Solution.}
We design \name that turns this insight into a pipeline that starts from the C2 reports that defenders already have and ends with a ranked list of addresses to investigate.
We call its input \emph{seeds}, referring to the domains and addresses that the feeds have reported as C2.
\name outputs the \emph{candidates}, the addresses that DNS records connect to the seeds and that no feed has reported, ordered from the most to the least likely to host a C2 server. A ranked list fits how defenders work. They can investigate a limited number of addresses, and the ranking shows them which of tens of thousands of candidates to investigate first.

\name has three components, as shown in Fig.~\ref{fig:workflow}. 
\emph{Seeding} collects and combines the C2 reports of several feeds, so that the expansion starts from as much of the reported C2 infrastructure as possible. \emph{Expanding} follows DNS records from the seeds to addresses that no feed has reported, and it removes shared infrastructure, such as CDN edges, that would connect the seeds to unrelated parties. \emph{Prioritizing} ranks the candidates with the ranking model that learns from the feeds' own history which candidates are reported later. To the best of our knowledge, \name is the first approach that combines (a) seeds with both the C2 domains and the C2 addresses of several feeds, (b) the DNS records of hundreds of thousands of seeds, and (c) a ranking of the addresses found (\S\ref{sec:related}).

\suppressfloats[t]
\input{figures/fig_workflow}

\noindent\textbf{Seeding.}
No single feed reports all known C2 servers, so the seeds must come from several feeds. General-abuse blocklists, however, also list scanners and spam sources, which would lead the expansion, which inherits whatever the seeds are, to scanner and spam infrastructure.
\name therefore combines public C2 feeds and takes only the reports that name a malware family or label the entry as C2 (\S\ref{sec:expansion}).
It also keeps the reports that name only an address, and the date of each report. With these dates, \name can build the seeds as of any chosen date, the \emph{snapshot date}, from the reports made by then. The dates also bound the expansion in time and provide the history that the ranking model
learns from.

\noindent\textbf{Expanding.}
We want to expand from the seed list to as many as possible of the \emph{unlisted} addresses, the addresses that no feed has reported as C2 by the snapshot date, without following DNS records that join unrelated infrastructure. 
We call a dated record that a domain resolved to an address a \emph{DNS link}.
The first obstacle is reach. A lookup of a seed domain today returns only its current address, and a seed address gives no domain to look up.
Passive-DNS archives hold the past, but they cover recently reported seeds poorly (\S\ref{sec:dns}).
\name therefore combines passive-DNS archives with its own lookups of the seed domains on many dates (\emph{active DNS}) and follows DNS links in both directions (Fig.~\ref{fig:workflow}). 
Pipeline~A follows a seed domain to its addresses, and Pipeline~B follows a seed address back to its domains and on to their other addresses.
The second obstacle is ambiguity, because many DNS links connect unrelated parties. A CDN edge or a large front end is an address that thousands of unrelated domains share, so it connects a seed to all of them. An old DNS link connects a seed to whoever holds the address now.
\name therefore 
removes  CDN edges, large front ends, and known sinkholes. It keeps a passive-DNS link only if it falls within 90 days of its seed's reports. 
The unlisted addresses that remain are the candidates.

\noindent\textbf{Prioritizing.} Prioritizing must put first the candidates that are most likely to host C2 servers (\S\ref{sec:setup}).
The challenge is that no labeled set of unreported C2 servers exists to learn from.
We therefore build the ranking model from the feeds' history.
At each past snapshot date, \name rebuilds the candidates, and the reports of the following 90 days show which of them a feed went on to report as C2 \mimok{servers} as the ground truth label.
We gauge the features of these candidates, including how many seeds reach it, its network characteristics such as the number of seed addresses in its /24 block, etc.
A detailed description of the features and training process for the ranking model is provided in \S\ref{sec:training} and \S\ref{sec:features}.

%% file: figures/fig_workflow.tex
\begin{figure}[tb]
\centering
\par
\definecolor{wfA}{HTML}{0B5CAD}
\definecolor{wfB}{HTML}{C25400}
\definecolor{wfC}{HTML}{0A7F5A}
\definecolor{wfD}{HTML}{6A3D9A}
\definecolor{wfSeed}{HTML}{B2182B}
\definecolor{wfInk}{HTML}{1A1A1A}
\definecolor{wfMute}{HTML}{3A3A3A}
\definecolor{wfGone}{HTML}{7A7A7A}
\newcommand{\wffont}{\fontfamily{phv}\fontsize{6.3}{7.3}\selectfont}%
\newcommand{\wffontl}{\fontfamily{phv}\fontsize{6.8}{7.8}\selectfont}%
\newcommand{\wfip}[2]{{\itshape #1}\textsubscript{#2}}%
\newcommand{\wfipp}[1]{{\itshape #1}$'$}%
\tikzset{
  wfpanel/.style={line width=0.9pt, rounded corners=4pt},
  wfhead/.style={font=\fontfamily{phv}\fontsize{8.2}{9}\selectfont\bfseries, anchor=west, inner sep=1pt},
  wfnum/.style={circle, fill=white, font=\fontfamily{phv}\fontsize{7}{8}\selectfont\bfseries, inner sep=0pt, minimum size=0.36cm},
  wflane/.style={font=\wffontl\bfseries, anchor=west, inner sep=0.5pt},
  wfbox/.style={font=\wffontl, text=wfInk, rounded corners=2pt, inner sep=2.2pt, minimum height=0.44cm},
  seed/.style={wfbox, draw=wfSeed, fill=wfSeed!10, line width=0.8pt},
  dom/.style={wfbox, draw=wfInk!75, fill=white, line width=0.7pt},
  addr/.style={wfbox, draw=wfA, fill=wfA!12, line width=0.8pt, inner sep=1.4pt, minimum width=0.56cm},
  gone/.style={wfbox, draw=wfGone, fill=white, dashed, line width=0.7pt, text=wfGone, inner sep=1.4pt, minimum width=0.56cm},
  lnk/.style={-{Stealth[length=2mm,width=1.5mm]}, draw=wfInk!85, line width=0.8pt},
  flow/.style={-{Stealth[length=2.2mm,width=1.7mm]}, draw=wfInk!80, line width=1pt},
  back/.style={-{Stealth[length=2mm,width=1.5mm]}, draw=wfD, dashed, line width=0.8pt},
  ann/.style={font=\wffont, text=wfMute, inner sep=0.5pt, align=left},
  wfscale/.style={font=\wffont, text=wfInk, align=center, inner sep=0.5pt},
  rank/.style={circle, fill=wfC, text=white, font=\fontfamily{phv}\fontsize{6.8}{7.8}\selectfont\bfseries, inner sep=0pt, minimum size=0.34cm},
  badge/.style={circle, line width=0.7pt, minimum size=0.46cm, inner sep=0pt},
}%
\begin{tikzpicture}[x=1cm,y=1cm]
  \newcommand{\wficon}[3][0.29cm]{\node[inner sep=0pt] at (#2) {\includegraphics[width=#1]{figures/icons/#3}};}
  \newcommand{\wfpanel}[5]{
    \fill[white, wfpanel] (#1,0) rectangle (#2,-4.6);
    \draw[wfInk, wfpanel] (#1,0) rectangle (#2,-4.6);
    \draw[wfInk, line width=0.9pt] (#1,-0.55) -- (#2,-0.55);
    \node[wfhead, text=#3] at (#1+0.14,-0.275) {#5};}
  \wfpanel{0}{2.2}{wfSeed}{1}{Seeding}
  \wfpanel{2.33}{9.45}{wfA}{2}{Expanding}
  \wfpanel{9.58}{11.68}{wfC}{3}{Prioritizing}
  \draw[wfInk!45, densely dashed, line width=0.6pt] (7.5,-0.55) -- (7.5,-4.6);
  \node[ann, anchor=north west] at (0.14,-0.68) {dated C2 reports\\from several feeds};
  \node[seed, anchor=west] (D) at (0.2,-1.7) {c2.example.net};
  \node[ann, anchor=north west, text=wfSeed] at (0.2,-1.98) {reported domain};
  \node[gone, anchor=west] (S) at (0.2,-2.6) {scanner};
  \draw[wfSeed, line width=1.1pt] ([xshift=4pt,yshift=-3.5pt]S.east) -- ([xshift=11pt,yshift=3.5pt]S.east) ([xshift=4pt,yshift=3.5pt]S.east) -- ([xshift=11pt,yshift=-3.5pt]S.east);
  \node[ann, anchor=north west, text=wfSeed] at (0.2,-2.88) {\textbf{dropped:}\\no C2 label};
  \node[seed, anchor=west] (B) at (0.2,-3.85) {\itshape b};
  \node[ann, anchor=north west, text=wfSeed] at (0.12,-4.13) {reported address};
  \node[wflane, text=wfA, anchor=north west, align=left] at (2.48,-0.68) {Pipeline A:\\domain $\rightarrow$ IP};
  \node[addr] (a2) at (5.85,-1.25) {\wfip{a}{2}};
  \node[addr] (a1) at (5.85,-2.35) {\wfip{a}{1}};
  \draw[lnk] (D.east) -- (a2.west);
  \draw[lnk] (D.east) -- (a1.west);
  \node[ann, anchor=west] at (6.23,-2.35) {reached by\\A and B};
  \node[wflane, text=wfA, anchor=north west, align=left] at (2.48,-2.82) {Pipeline B:\\IP $\rightarrow$ domain $\rightarrow$ IP};
  \node[dom, anchor=west] (N) at (3.12,-3.85) {dyn.example.org};
  \node[addr] (bp) at (5.85,-3.85) {\wfipp{b}};
  \draw[lnk] (B.east) -- (N.west) node[pos=0.845, above=1.5pt, ann] {1st hop};
  \draw[lnk] (N.east) -- (bp.west);
  \draw[lnk] (N.north east) -- (a1.south) node[pos=0.6, right=2.5pt, ann] {2nd hops};
  \node[ann, anchor=west] at (6.23,-3.85) {reached\\only by B};
  \node[wflane, text=wfB] at (7.62,-0.85) {Filter};
  \draw[flow] (7.40,-1.25) -- (7.72,-1.25);
  \draw[flow] (7.40,-2.35) -- (7.72,-2.35);
  \draw[flow] (7.40,-3.85) -- (7.72,-3.85);
  \node[gone] at (8.0,-1.25) {\wfip{a}{2}};
  \draw[wfSeed, line width=1.1pt] (7.84,-1.41) -- (8.16,-1.09) (7.84,-1.09) -- (8.16,-1.41);
  \node[ann, anchor=west, text=wfSeed] at (8.34,-1.25) {\textbf{dropped:}\\CDN edge};
  \node[addr] at (8.0,-2.35) {\wfip{a}{1}};
  \node[ann, anchor=west, text=wfC] at (8.34,-2.35) {\textbf{kept}};
  \node[addr] at (8.0,-3.85) {\wfipp{b}};
  \node[ann, anchor=west, text=wfC] at (8.34,-3.85) {\textbf{kept}};
  \draw[flow] (8.95,-2.35) -- (9.80,-1.5);
  \draw[flow] (8.95,-3.85) -- (9.80,-2.6);
  \node[rank] at (9.99,-1.45) {1};
  \node[addr] at (10.52,-1.45) {\wfip{a}{1}};
  \node[ann, anchor=north west] at (9.75,-1.75) {2 seeds, A \& B};
  \node[rank] at (9.99,-2.55) {2};
  \node[addr] at (10.52,-2.55) {\wfipp{b}};
  \node[ann, anchor=north west] at (9.75,-2.85) {1 seed, B only};
  \node[ann, align=center] at (10.63,-3.85) {\name, trained\\on past C2 reports};
\end{tikzpicture}

\caption{The three components of \name on a hypothetical example. Seeding keeps a reported domain and a reported address and drops a scanner that has no C2 label. Expanding follows their DNS links to three addresses and removes one of them, a CDN edge. Prioritizing ranks the two candidates that remain.}

\label{fig:workflow}
\vspace{-2mm}
\end{figure}
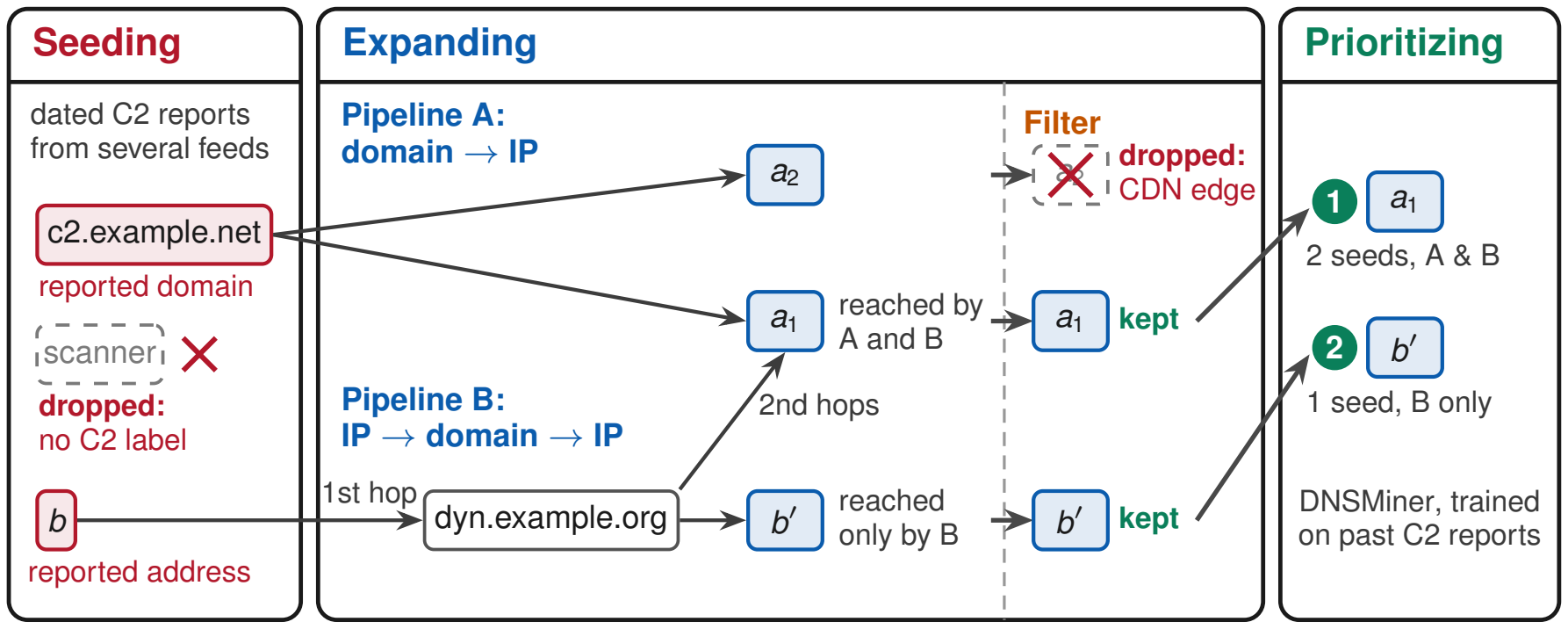

%% file: sections/04-data.tex
\section{DNS Expansion: From Seeds to Candidates}
\label{sec:expansion}
This section explains how \name finds the \vrTzeroCandidates{} candidates that it ranks in \S\ref{sec:setup}.
Our goal is to discover the addresses that share DNS history with reported C2 infrastructure but that no feed has reported. This is hard for two reasons. First, a lookup of a reported domain today cannot recover the addresses it used before, and a report that names only an address gives no domain for a forward lookup.
Therefore, starting from the seeds (described in Section~\ref{sec:data}), we combine active and passive DNS and expand from both reported domains and reported addresses (\S\ref{sec:dns}). Second, DNS also connects unrelated infrastructure. A reported domain may resolve to a CDN edge that serves thousands of other domains, and an old record may point to an address that has since changed hands. We therefore bound the expansion and remove shared infrastructure, although these limits may also exclude C2 servers that use shared services (\S\ref{sec:bounds}).
Section~\ref{sec:candidate-space} summarizes the produced candidates. All counts are for our snapshot date \Tzero{} (October~1, 2026).



\subsection{Seed Collection}
\label{sec:data}
We start to collect domains and addresses that public feeds have reported as C2, which we refer to as the seeds.
We take them from the public C2 sources in our collection, but only from reports that name a malware family or label the entry as C2, because the expansion inherits whatever the seeds are, and a seed that is a scanner or a spam source would lead to scanner and spam infrastructure. 
For the same reason, general-abuse blocklists such as CINS Army and GreenSnow are not seeds, and an address on them, or reached only through them, never becomes a candidate. Reported C2 domains come from ThreatFox~\cite{threatfox}, its bulk exports and AlienVault OTX. Reported C2 addresses come from the same sources and from Feodo Tracker, a public Cobalt Strike C2 feed and C2 lists published on GitHub.
At \Tzero{} the seeds number \numSeedDomains{} domains and \numSeedIPsLabelled{} addresses.
\input{tables/tab_seeds}


Table~\ref{tab:seeds} shows what this seed set looks like, as collected from these feeds rather than as a picture of C2 in general.
Three families dominate: \chSeedTopFamilyName, \chSeedSecondFamilyName{} and \chSeedThirdFamilyName{} make up \chSeedTopThreeFamilyPct\% of the seeds that name a family, so their hosting habits shape the candidates, and this skew is a bias that the candidates inherit (\S\ref{sec:candidate-space}). The seed addresses span many networks, and the ten largest hold only \chSeedTopTenAsPct\% of them. The most common ports are the web ports 443 and 80, about a third of the reported ports. 
Neither the networks nor the ports offer an obvious place to look for unreported C2 servers, which is why we expand through DNS. Network information still helps to order the candidates, and \name uses it in its ranking (\S\ref{sec:features}).

\subsection{DNS Data and Expansion Routes}
\label{sec:dns}
\label{sec:pipelines}
\label{sec:pipelineB}


To discover addresses beyond those already reported, we combine current and historical DNS observations, because active and passive DNS cover different parts of the history of a domain. Our own repeated resolution of the seed domains (\emph{active DNS}) shows where they point now. Historical passive DNS from Mnemonic~\cite{mnemonicpdns}, DNSDB~\cite{dnsdb} and CIRCL~\cite{circlpdns}, queried by domain and by address and completed with reverse-DNS (PTR) names, shows where they pointed before (Table~\ref{tab:data}). Passive DNS covers recent seeds poorly, since the providers answered for \numPdnsAnsweredYearTwentyFive{} of the seed domains first reported in 2025 but only \numPdnsAnsweredYearTwentySix{} of those from 2026, so for recent seeds the expansion relies mostly on our own lookups. Every DNS link carries a date, the provider's first- and last-seen times or the run date of our lookup. 
\jamirevise{We do not use the DNS records of VirusTotal (\S\ref{sec:background}), because VirusTotal is one of our validation sources (\S\ref{sec:labels})}

\input{tables/tab_data}

Because the feeds report both domains and addresses, \name follows the seeds along two routes. \emph{Pipeline~A} starts from a seed domain and collects the addresses it resolved to, including the addresses of names under it that passive DNS returns.
\emph{Pipeline~B} starts from a seed address, finds the domains that resolved to it, and collects the other addresses of those domains. One round of expansion applies each route once to the original seeds. A second round would apply the routes again to the addresses that the first round finds, which is what makes the expansion recursive.
\name keeps the union of the addresses that the two routes reach, and an address that both routes reach counts once. The two routes complement each other.
Without Pipeline~B, the many reports that name only an address would lead nowhere, and without Pipeline~A, the resolution history of reported domains would be lost. Pipeline~A does most of the work, but Pipeline~B is not redundant, since \chCandBOnly{} of the final candidates can be reached only through it (Table~\ref{tab:accounting}).



\subsection{Expansion Bounds and Filtering}
\label{sec:bounds}
\label{sec:eligible}

Not every DNS link is a useful lead.
A reported domain may resolve to a CDN edge that serves thousands of unrelated domains, an old record may point to an address that has since changed hands, and a second round of expansion would reach addresses whose only tie to a seed runs through other unlisted addresses. Followed without limits, these links bring in large numbers of unrelated addresses. \name therefore keeps a DNS link only if it is recent relative to its seed's report and its address is not shared with many unrelated domains, and it expands for one round only. Each limit gives up some coverage in exchange for fewer links to unrelated operators.

A passive-DNS record counts only if the period between its first and last observation overlaps the 90 days before its seed's first report or the 90 days after its last report (the \emph{90-day rule}). The rule removes \numWindowDropped{} addresses whose only link to a seed is outside the window, most of them through records last observed more than 90 days before the seed was first reported. Our own lookups are not windowed, since they show where a seed domain resolves at the time of the lookup, which no window around a past report can place. 
\name expands for one round only. After one round, every candidate has a direct DNS link to a seed, that is, to a reported C2 domain or IP address. A second round would start from the unreported addresses of the first round, so a second-round address would have no direct DNS link to a seed and weaker evidence of a C2 server. We evaluate a second round in \S\ref{sec:res-bounds}.

Shared infrastructure is removed in two ways. Pipeline~B skips a seed address to which more than 50 domains resolved and a domain that resolved to more than 25 addresses, since such hubs connect operators who have nothing to do with each other. We fixed the time window and these fan-out caps before looking at any outcome. The filters then remove three kinds of shared infrastructure, none of them using labels (Table~\ref{tab:accounting}, bottom left). 
CDN edges are by far the largest group, \numCdnEdgePct{} of the unlisted addresses (Appendix~\ref{app:cdn} lists the CDN networks).
The list carries no date and is the same at every date (\S\ref{sec:discussion}). Large front ends, addresses that served at least \numRevFrontEndThreshold{} domains, and known sinkholes remove fewer than a thousand more. Removing CDN edges has a cost. When a C2 domain is served through a CDN, DNS shows only the CDN edge, which also serves many unrelated domains, so \name cannot follow such a domain to its server, and the families that rely on CDNs leave few candidates (\S\ref{sec:candidate-space}).

Finally, three eligibility rules remove \numAsOfRemoved{} more addresses, each for its own reason. An address that a feed had already reported as C2 before the snapshot date is not unreported, so it is not a candidate. An address reached only through general-abuse lists is excluded for the same reason that these lists are not seeds. 
An address reached only through a reverse lookup of the address itself is excluded. A \emph{reverse lookup} asks a passive-DNS provider which domains an address has served, and it is not a PTR record. We made our reverse lookups in 2026, and which addresses we looked up depended on which had become seeds by then, so at an earlier date such a link would rest on information from after it (\S\ref{sec:lookahead-design}).
We apply all three rules at every date, so that the candidates are built the same way in every evaluation round. None of the rules in this subsection uses a report published after the snapshot date as input.

\input{tables/tab_accounting}

Table~\ref{tab:accounting} follows the addresses through expansion and filtering. The two routes reach \numExpandedTotal{} addresses. About a quarter of them are seed addresses already, which leaves \numCandidates{} \emph{unlisted} addresses, and the filters and eligibility rules leave the \vrTzeroCandidates{} \emph{candidates}. Section~\ref{sec:res-bounds} varies the time window, the fan-out caps, the front-end threshold and the depth, and shows how the candidates and the ranking change. It does not vary the CDN list.


\subsection{Candidate Characterization}
\label{sec:candidate-space}

\input{figures/fig_networks}

The main thing DNS expansion adds is reach into places a defender would not otherwise look. \chCandNoSeedBlockPct\% of the candidates lie in /24 blocks that contain no reported C2 address, so a search restricted to the /24 neighborhoods of reported addresses would never find them. Filtering also changes the shape of the address set (Fig.~\ref{fig:networks}). Before filtering, the unlisted addresses are concentrated, and ten networks, mostly CDNs, hold \chUnlistedTopTenAsPct\% of them. After filtering, the candidates are spread over \chCandAses{} networks, about as widely as the seed addresses, and the largest networks are hosting providers.

\input{figures/fig_families}

The coverage of \name is uneven across malware families (Fig.~\ref{fig:families}). Each bar shows the unlisted addresses that one family's seeds reach and how many of them survive filtering. \chCdnTopFamilyName{} and Lumma Stealer reach the most addresses but leave almost no candidates, because their domains are served through CDNs. Remote-access trojans such as AsyncRAT, Remcos and XWorm behave the opposite way in our data, since their DNS links end on hosting that passes our filters and most of what they reach remains. Few candidates link to more than one family (\chCandMultiFamilyPct\%), and nearly half link only to seeds without a family.

The candidates differ widely in how strongly they are tied to reported C2. Some share a domain and a /24 block with a seed reported last week, and others rest on a single passive-DNS record. With \vrTzeroCandidates{} of them, a defender cannot check them all and needs to know where to start.  Analyst time is the scarce resource of security teams~\cite{bouwman2020cup}, and the alerts that these teams receive already exceed what their analysts can examine~\cite{hassan2019nodoze}.
Section~\ref{sec:setup} describes how \name provides that order.

%% file: tables/tab_seeds.tex
\begin{table}[t]
\centering
\footnotesize
\setlength{\tabcolsep}{3pt}
\caption{Seeds at \Tzero{} by malware family, origin network and port. Each block lists the ten largest entries with their share in \mimok{percent}. Family shares are taken over the seeds that name a family, network shares over the seed addresses, and port shares over the reports that give a port. The seed addresses are widely spread, and the ten largest networks hold only \chSeedTopTenAsPct\% of them.}
\label{tab:seeds}
\begin{tabular}{@{}lrlrrr@{}}
\toprule
Family & \% & Origin network & \% & Port & \% \\
\midrule
ClearFake & 15.0 & Amazon (AS16509) & 4.6 & 443 & 21.0 \\
Cobalt Strike & 14.4 & DigitalOcean (AS14061) & 4.4 & 80 & 13.6 \\
MetaStealer & 12.7 & Tencent (AS45090) & 4.4 & 8080 & 2.5 \\
QakBot & 4.5 & Alibaba (AS37963) & 3.9 & 31337 & 2.1 \\
Mirai & 4.2 & Hetzner (AS24940) & 2.4 & 8443 & 1.9 \\
AsyncRAT & 3.5 & Vultr (AS20473) & 2.1 & 995 & 1.5 \\
Lumma Stealer & 2.7 & OVH (AS16276) & 1.9 & 2222 & 1.3 \\
Remcos & 2.6 & Microsoft (AS8075) & 1.5 & 8888 & 1.3 \\
Sliver & 2.2 & ColoCrossing (AS36352) & 1.5 & 3333 & 1.2 \\
Formbook & 2.2 & Huawei Cloud (AS55990) & 1.3 & 2404 & 1.1 \\
\midrule
Top ten & 63.7 & Top ten & 27.9 & Top ten & 47.5 \\
\bottomrule
\end{tabular}
\end{table}

%% file: tables/tab_data.tex
\begin{table}[t]
\centering
\small
\caption{DNS data that \name uses, with the number of records and the collection period of each source. Active DNS is our own lookups of the seed domains, and passive DNS was queried both by seed domain and by seed address. All collections ended before \Tzero.}
\label{tab:data}
\begin{tabular}{lrl}
\toprule
Store & Records & Collected\\
\midrule
Active DNS answers (our resolvers) & 8{,}419{,}413 & 2025-12-25 -- 2026-09-01 \\
Passive DNS, queried by domain & 31{,}217{,}553 & 2026-03-03 -- 2026-07-10 \\
Passive DNS, queried by IP & 66{,}809{,}649 & 2026-06-03 -- 2026-09-30 \\
Earlier IP-side passive DNS and PTR & 20{,}345{,}051 & 2026-03-22 -- 2026-06-29 \\
PTR lookups & 596{,}439 & 2026-08-23 -- 2026-08-25 \\
\bottomrule
\end{tabular}
\vspace{-2mm}
\end{table}

%% file: tables/tab_accounting.tex
\begin{table}[t]
\centering
\small
\caption{Addresses at \Tzero{} from expansion to candidates. The top part counts the addresses that each expansion route reaches and how many of them are unlisted. The bottom part shows how filtering turns the unlisted addresses into candidates, and which routes reach the candidates. CDN edges are by far the largest group that filtering removes.}
\label{tab:accounting}
\begin{adjustbox}{max width=\linewidth}
\begin{tabular}{lrrrr}
\toprule
Route & Seeds with a hit & Addresses & Already seeds & Unlisted \\
\midrule
A: active DNS & \numAdnsSeedDomains{} dom. & \numAdnsIPs & \numAdnsSeedIPs & \numAdnsNonSeed \\
A: passive DNS, 90-day rule & \numPdnsSeedDomains{} dom. & \numPdnsIPs & 5{,}317 & \numPdnsNonSeed \\
Pipeline A (union) & & 94{,}747 & 6{,}674 & \numAUnionNonSeed \\
Pipeline B & \numBSeedsWithDomain{} IPs & \numBReachedIPs & \numBAlreadySeed & \numBNonSeed \\
\midrule
A $\cup$ B & & \numExpandedTotal & \numExpandedSeeds & \numCandidates \\
\bottomrule
\end{tabular}
\end{adjustbox}

\vspace{6pt}
\begin{tabular}[t]{lr}
\toprule
Step & Addresses \\
\midrule
Unlisted addresses & \numCandidates \\
$-$ CDN edges & \numRevListedCdn \\
$-$ large front ends & \numRevFrontEnds \\
$-$ known sinkholes & \numRevSinkholes \\
$-$ time rules & \numAsOfRemoved \\
\midrule
Candidates & \vrTzeroCandidates \\
\bottomrule
\end{tabular}
\hspace{1.5em}
\begin{tabular}[t]{lr}
\toprule
Candidates reached by & \\
\midrule
Pipeline A only & \chCandAOnly \\
Pipeline B only & \chCandBOnly \\
Both & \chCandBoth \\
\midrule
All & \vrTzeroCandidates \\
\bottomrule
\end{tabular}
\vspace{-2mm}
\end{table}

%% file: figures/fig_networks.tex
\begin{figure}[t]
\centering
\includegraphics[width=\linewidth]{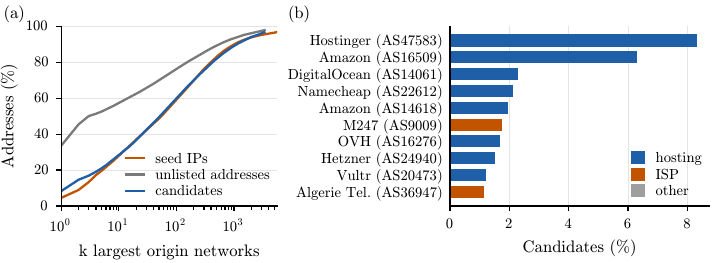}
\caption{Origin networks of the seed addresses, the unlisted addresses and the candidates at \Tzero. (a)~Share of each set that its $k$ largest networks hold. A curve that rises fast means that few networks hold most of the set. (b)~The ten networks with the most candidates, shaded by network type. Filtering removes the CDN-heavy networks, so the candidates are spread about as widely as the seed addresses, and hosting providers lead.}
\label{fig:networks}
\vspace{-4mm}

\end{figure}

%% file: figures/fig_families.tex
\begin{figure}[t]
\centering
\includegraphics[width=\linewidth]{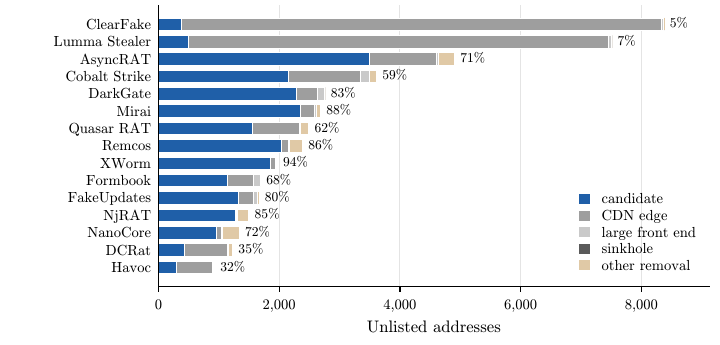}
\caption{Unlisted addresses and candidates per malware family, for the 15 families that reach the most unlisted addresses. Each bar is the unlisted addresses that the seeds of one family reach, split into the candidates that remain and the shared infrastructure that filtering removes. Families served through CDNs keep few candidates, and remote-access trojans keep most.}
\label{fig:families}
\vspace{-2mm}
\end{figure}

%% file: sections/05-setup.tex
\section{Prioritizing the C2 Candidates}
\label{sec:setup}

Prioritizing is the third component of \name. Expanding leaves \vrTzeroCandidates{} candidates at \Tzero, more than a defender can examine (\S\ref{sec:candidate-space}), so the candidates most likely to host C2 servers must come first. The difficulty is that no source tells us which candidates host C2 servers, so there are no such labels to learn from.
Our key idea is to learn from the feed history. For a past date, we know which features of a candidate are likely \mimok{to} lead to it being reported as C2 afterwards. We train a model on this history and use its scores to rank the candidates.
We present the features that we capture (\S\ref{sec:features}), and then describe our labeling and training (\S\ref{sec:training}). Section~\ref{sec:evalsetup} describes how we evaluate the ranking.

\subsection{Features}
\label{sec:features}

\input{tables/tab_features}

We consider two kinds of evidence that separate a strong candidate from a weak one, and the 17 features of our model capture them in two groups (Table~\ref{tab:features}).
(a) The 13 \emph{DNS-linkage} features capture how DNS records connect a candidate to the seeds. Several seeds that reach a candidate through recent DNS links are stronger evidence than one old passive-DNS record. These features therefore count the seeds and the routes (active DNS, passive DNS and Pipeline~B) that reach the candidate, record the malware families and the feeds of those seeds, and measure how close in time a DNS link is to its seed's report and how many days before the snapshot date the latest DNS link was observed.
(b) The four \emph{neighborhood} features describe the candidate's network.
Malicious addresses cluster in network space~\cite{collins2007uncleanliness,moura2014badneighborhoods}, so a candidate in a /24 block that already holds reported C2 addresses is more suspect than one in a block that holds none. These features record whether the candidate's origin network is a hosting network or an access provider, how many seed addresses share its /24 block (the feature \emph{seed IPs in the /24}), and what share of the addresses we hold in that network are seed addresses.
The first group holds what the expansion contributes, and the second what an analyst who searches around reported addresses already knows. We keep the two groups apart so that the results can show what each adds (\S\ref{sec:res-baselines}). Every feature is computed from records dated at or before the snapshot date (\S\ref{sec:lookahead-design}), and none requires contact with a candidate.

\subsection{Labels and Training}
\label{sec:training}

\input{tables/tab_quarters}
To learn how these features are related to whether the server being C2 or not, we take the labels from the history of the feeds to train a model.
At snapshot dates three months apart, from October 2024 to \Tzero{} (Table~\ref{tab:quarters}), \name rebuilds the seeds, the DNS links and the candidates from what was known on that date. A candidate is \emph{positive} if a feed first reported it as C2 in the following 90 days and \emph{negative} otherwise.
We take these reports from ThreatFox~\cite{threatfox}, the only feed in our collection whose public export continues past \Tzero, and from here on \emph{the feed} means ThreatFox. The seeds still come from all feeds (\S\ref{sec:data}). Positives are rare. The feed reports between \numListedShareLowest\% and \numListedShareHighest\% of the candidates within 90 days.

A negative is a candidate that the feed did not report in those 90 days, not a candidate known to be benign, because a C2 server can operate without being reported. We apply no correction for these unlabeled candidates~\cite{elkan2008pu}.
It therefore learns which candidates the feed goes on to report, which is not the same as which candidates host C2 servers (\S\ref{sec:discussion}). For this reason, a second evaluation judges the ranking with a source outside the feed (\S\ref{sec:labels}).

\noindent\textbf{Model.} 
We chose boosted trees because they fit three properties of our data. (a) The features are of different kinds, namely counts, days, shares and binary flags (Table~\ref{tab:features}), and some take extreme values. A tree only compares a feature with a threshold, so it needs no rescaling and extreme values do not distort it. (b) The evidence acts in combination. For example, a DNS link means more when it is recent and when its address serves few domains (\S\ref{sec:bounds}). Trees learn such combinations, while a linear model adds up the features one by one. (c) The positives are rare, so a flexible model could fit noise. Boosted trees let us limit this flexibility, and we use trees of depth 3 and stop adding trees early. Tree-based models also remain the state of the art for tabular data~\cite{grinsztajn2022tree}. Our experiments confirm the choice, since neither a simpler model nor a model built for ranking does better (\S\ref{sec:res-micro}).

We fixed the settings together with the learner, so no test result influenced them, and balanced class weights offset the rarity of the positives.
The model that ranks the candidates of a snapshot date is trained only on the earlier snapshot dates whose 90 days had ended by that date, so that no label comes from after it. The final model, which ranks the candidates at \Tzero, is trained on the \vrTrainingDates{} snapshot dates from October 2024 to July 2026, with \vrTrainingPositives{} positives among \vrTrainingRows{} candidate rows. Sorting the candidates by score, highest first, gives the ranking. A defender works down this list from the top. At \Tzero{} the top 5\% holds \numTopFiveTzero{} candidates and the top 20\% holds \numTopFifthTzero.

%% file: tables/tab_features.tex
\begin{table}[t]
\centering
\footnotesize
\caption{The 17 features of \name in two groups. The 13 DNS-linkage features describe how DNS links connect a candidate to the seeds, and the four neighborhood features describe the candidate's network. All features use only records dated at or before the snapshot date.
\mim{If space permits, could we dedicate a row for a feature and describe it clearly? In this state, it is taking effort to identify them precisely.}}\jami{Thanks Mimon Noted I will try to revise this one 
}
\label{tab:features}
\setlength{\tabcolsep}{3pt}
\begin{tabular}{@{}p{0.27\linewidth}p{0.69\linewidth}@{}}
\toprule
Feature & What it describes \\
\midrule
\multicolumn{2}{@{}l}{\emph{DNS linkage: how the candidate is linked to seeds (13)}} \\
Routes, PTR only & how many of active DNS, passive DNS and Pipeline~B reach it;whether it is reached only through the PTR name of a seed address \\
Seeds, C2-typed seeds & distinct seeds linked to it; those whose report types them as C2 \\
Families, feeds & distinct malware families and feeds of its linked seeds \\
Report gap, gap missing & days between a link and its seed's report; whether that gap is undefined \\
Link span, days since link & span of its DNS links; days since the latest one \\
Active-DNS days & days on which our active DNS returned it \\
Domains, seed share & registrable domains seen resolving to it; share of them that are seeds \\
\midrule
\multicolumn{2}{@{}l}{\emph{Neighborhood: where the candidate sits (4)}} \\
Hosting, ISP & whether its origin network is a hosting network or an access provider \\
Seed IPs in the /24 & seed addresses in its /24 block \\
AS seed share & share of seed addresses among the addresses we hold in its origin network \\
\bottomrule
\end{tabular}
\vspace{-2mm}
\end{table}

%% file: tables/tab_quarters.tex
\begin{table}[t]
\centering
\footnotesize

\caption{Seeds, candidates and later C2 reports at each snapshot date. Each row is \name run with only the data known at that date. Reported counts the candidates that the feed first reported as C2 in the following 90 days. Use shows whether the date trains \leadrank, serves as a test cutoff, or both. At every date the feed reports fewer than 1\% of the candidates. $^{*}$At \Tzero, reports of the first four weeks only.}
\label{tab:quarters}
\setlength{\tabcolsep}{3pt}
\begin{tabular}{@{}lrrrrrrl@{}}
\toprule
 & \multicolumn{2}{c}{Seeds} & & Via & \multicolumn{2}{c}{Reported} & \\
Date & domains & IPs & Candidates & active DNS & next 90 d & \% & Use \\
\midrule
Oct 2024 & 49{,}721 & 103{,}454 & 13{,}429 & -- & 45 & 0.34 & train \\
Jan 2025 & 61{,}507 & 110{,}046 & 15{,}023 & -- & 37 & 0.25 & train \\
Apr 2025 & 106{,}712 & 115{,}505 & 18{,}454 & -- & 107 & 0.58 & train \\
Jul 2025 & 142{,}128 & 127{,}495 & 24{,}672 & -- & 119 & 0.48 & train \\
Oct 2025 & 157{,}696 & 140{,}829 & 29{,}623 & -- & 107 & 0.36 & train, test cutoff \\
Jan 2026 & 193{,}990 & 154{,}819 & 32{,}879 & 1{,}793 & 43 & 0.13 & train, test cutoff \\
Apr 2026 & 217{,}812 & 162{,}045 & 43{,}860 & 13{,}848 & 56 & 0.13 & train, test cutoff \\
Jul 2026 & 237{,}810 & 167{,}787 & 48{,}013 & 18{,}293 & 100 & 0.21 & train, test cutoff \\
Oct 2026 & 254{,}624 & 173{,}571 & 50{,}206 & 20{,}561 & 40$^{*}$ & -- & \name (\Tzero) \\
\bottomrule
\end{tabular}
\vspace{-4mm}

\end{table}

%% file: sections/06-results.tex
\section{Evaluation}
\label{sec:evalsetup}

We first present the evaluation setup and the baseline approaches that we use as reference (\S\ref{sec:lookahead-design}). We then present our results for the overall effectiveness of \name (\S\ref{sec:res-lookahead}) and further test the performance of its individual components (\S\ref{sec:res-micro}).

\subsection{Evaluation Setup}
\label{sec:lookahead-design}
\noindent\textbf{End-to-End Evaluation Method.}
We evaluate the end-to-end performance of \name using  \emph{held-out tests}.
\miok{
We emulate deploying \name at a past date by limiting the ingested data up to a date, and we check whether its candidate C2 servers are \jamirevise{later reported as C2 servers by one threat feed, ThreatFox, which we call the feed (\S\ref{sec:training})}.
We follow three steps. First,  we take one of the snapshot dates of Table~\ref{tab:quarters} as the \emph{cutoff}. Second,
 we allow \name to consume the  data up until the cut-off date (\S\ref{sec:training}).
Finally, we  check whether the candidates identified by \name are reported as C2 within the 90 days after the cutoff date.
We conduct four held-out tests, at the last four snapshot dates before \Tzero,which we set to October 1, 2026 \miii{WHat is To: a date? WHy not give the date: "T-o which we set to 21st of March 1999} \jami{done}.
\jamirevise{In total, the four tests have \vrPooledModelListings{} records of candidates that the feed reported as C2.}
\miii{I know you defined reports earlier, but to me it sounds weird still: "entries" or "records" is much better}
}\jami{done}
\zt{Again, why not doing live proving using the outcome produced by \name? This will be reviewers' first reaction to what shall be evaluated}\jami{I understand the live probing concern. I am thinking if we can say the following 
""not doing live probing for two reasons. First, a probe confirms a C2 server only when it speaks the protocol of that malware family, which requires a malware binary or a signature for each family~\cite{xu2014autoprobe,davanian2024c2miner}, while later reports cover every family. Second, later reports exist for past dates, which a probe cannot cover.""}
\zt{for 1, are you suggesting doing live probing is hard? It's not very clear to me why (esp. given works from Mimon which is indeed focusing on probing C2)
For your second point, I don't get it. You cannot cover the past, but you can definitely validate and probe the current malware}\jami{I understand we dont have actually a strong argument why we did not do it. I think primarily we skipped it because we did not have enough candidates of families such as Mirai, Gafgyt, which we can actively probe.}

\noindent\textbf{Evaluation Metrics.}
{\miok Evaluating our method is challenging given the lack of an established benchmark. We  attempt to evaluate the effectiveness of method in identifying C2 servers by considering also its effectiveness in ranking C2 candidates by our confidence score.
Namely, \jamirevise{we validate with the evidence that we can observe, and check whether the candidates that the feed later reports as C2 are the ones that our confidence score ranks highest.}
We quantify this with the {\bf top-$k$\% share}.
The top-$k$\% share is the percentage of the candidates later reported in the feed that are among the top $k$\% of the previously-unreported candidates ranked by \name. To calculate this metric, we first rank the candidates with \name and pick the top-$k$\% ranked candidates. Then, we determine what percentage of the candidates that \jamirevise{the feed later reports} are among these picked top-$k$\% candidates. For example, if \jamirevise{the feed later reports} 100 candidates and 70 of these are in the top 20\% of the ranking, the top-20\% share is 70\%.
}

\jamirevise{We also report the {\bf AUC} as a secondary metric. The AUC is the probability that a \jamirevise{reported} candidate ranks above an unreported one.}

\miii{I can't understand the "yield metric". Explain slowly, build it up: We select 1K candidates (how? Is it contiguous?), do you repeat these 1K intervals, 95\% of what distribution? Where do /24 blocks appear?}\jami{Removed actually we don't have them in the paper}

\noindent\textbf{Baselines and ablations.}
We compare \name with three baseline approaches that rank the same candidates with different methods.
First, {\bf baseline \blockrank{}} ranks the candidates by the number of seed addresses in their /24 block, that is, by the feature {\bf seed IPs in the /24} alone. It applies the earlier finding that malicious addresses cluster in network space~\cite{collins2007uncleanliness,moura2014badneighborhoods}. Second, {\bf baseline  DNS only} is a ranking model \miii{"model" of what? Find a new term, unless we discussed "models" earlier} \jami{done} trained in the same way as \name on the 13 DNS-linkage features alone. Third, {\bf baseline Random} that randomly orders the candidates.

We also \jamirevise{conduct an ablation study. We repeat the four held-out tests and} remove a few related features at a time.
\miii{"namely within its /24 subnetwork"?}\jami{fixed}
\miii{is it one feed or multiple feeds, plural?}
\miii{"block" or subnetwork? let's stick to one!} 
\miii{define who is them: maybe do shorter sentences too} \jami{revised}

\noindent\textbf{Validating Ranking Effectiveness.}
\label{sec:labels}
\jamirevise{\jamirevise{In addition to the held-out tests, we} validate the effectiveness of the ranking against VirusTotal~\cite{virustotalapi}.}
\jamirevise{We use VirusTotal for two reasons. First, the held-out tests cover only the \vrPooledModelListings{} candidates that the feed later reported. For any IP address, VirusTotal returns the verdicts of security engines and the malware files that contacted the address (\S\ref{sec:background}), so we can check a random sample of all candidates, reported or not. Second, \name does not use VirusTotal at any step, so this validation does not rest on data that \name has already used. We ask whether the candidates at the top of the ranking show malware evidence on VirusTotal more often than the candidates at the bottom.}
\zt{I'm genuinely confused what's the difference between this and the first experiment. Isn't the first also checking how highly ranked candidates are actual C2 or not? I understand the metrics is different (here it's sampling and the first was percentage) but wasn't it also checked against VirusTotal?}\jami{added a line. Mainly, the first experiment uses only the later reports of the threat feed, not VirusTotal. This one uses VirusTotal, a second source that \name does not use, and the text now states this difference.}
\zt{so virustotal is not a threat feed? what's the difference? Is virustotal more accurate or less accurate? If virustotal is less accurate, why do we even need it given we already have that overall experiments?}\jami{yes professor its not a general public threat feed rather used commercially for the IP, domain reputation along with other services.I tried revising it again. }

We divide the ranking at \Tzero{} into seven \emph{rank bands}, the top 5\%, then 5--10\%, 10--20\%, 20--30\%, 30--40\%, 40--50\% and the bottom half, and we draw \vrPooledDrawnPerBand{} candidates at random from each band\jamirevise{, without the \vrSeenModelListings{} candidates that the feed reported after \Tzero}. Our metric is the per cent of the sampled addresses of a band that carry a VirusTotal label. A label is evidence about an address and not the confirmation of a C2 server (\S\ref{sec:background}). We use two labels. (a) An address has \emph{C2-family evidence} if VirusTotal lists a file that contacted the address, is detected as malicious, and belongs to one of the \numCTwoFamilyNames{} malware families that the feed associates with C2. (b) An address has \emph{engine flags} if at least two engines mark it malicious or suspicious, not counting seven engines that republish our seed feeds. For scale, we label two \emph{reference groups} in the same way. They are the \vrKnownCTwoAddresses{} candidates that the feed reported as C2 in a held-out test or in \jamirevise{the four weeks after \Tzero}, and \vrPopularAddresses{} addresses that serve popular websites~\cite{lepochat2019tranco}. We drew the sample in two parts of \vrDrawnAddresses{} addresses each. Before sending any query, we fixed the \emph{first sample}, the labels and one statistical test, that the C2-family rate of the top band is higher than that of the bottom half. The \emph{second sample}, drawn after the first was read, replicates it.

\jamirevise{We further conduct experiments to check the effectiveness of \name's key components.} As a microbenchmark, we evaluate how well our ML model is compared with other alternatives. Recall that \name ranks the candidates with boosted trees (\S\ref{sec:training}).
We replace the boosted trees with other models, including logistic regression, which is a simpler model, and a model that is built specifically for ranking. Everything else stays the same, namely the candidates, the features, the training data and the four held-out tests. We compare the models by the AUC of their rankings.

Finally, we evaluate the bounds of the expansion shown in \S\ref{sec:bounds}. The bounds limit how far \name follows DNS records from a seed.
\name follows them for one round and only within 90 days of a report. We change one bound at a time. For example, we set the 90 days to 30 or to 180 days, or we add a second round. We then rerun \name on the four held-out tests \jamirevise{or, for the second round, at \Tzero{}} (Appendix~\ref{app:bounds}). We compare the number of candidates, the number of reports and the top-20\% share with those of the original bounds.


\subsection{Overall Evaluation Results}
\label{sec:res-lookahead}
\label{sec:results}
\input{tables/tab_lookahead}

\noindent\textbf{Held-out tests.}
\jamirevise{In each of the four held-out tests, we show that most of the candidates that the feed reported as C2 in the next 90 days were already in the top fifth of \name's ranking.
Table~\ref{tab:lookahead} gives one row per held-out test.}
We also count the reports of the four held-out tests together and call this the \emph{pooled} result. Of these \vrPooledModelListings{} reports, \vrPooledModelTopTwenty\% 
lie in the top 20\% of the ranking of their test,
more than four times what a random fifth would hold.
The weakest, at the April 2026 cutoff, still holds \vrThirdModelTopTwenty\% of its reports in its top 20\%.

\input{figures/fig_lookahead}
Fig.~\ref{fig:lookahead} shows the top-$k$\% share for every $k$. \name's curve climbs steeply at the top of the ranking and is nearly flat after the top 20\%. The bottom half of the ranking holds only \numPooledModelBottomHalf\% of the reports.
We also ran \name at \Tzero, our most recent snapshot date, and compared its ranking with the reports of the following four weeks. We call this run the \emph{confirmation} and keep it apart from the held-out tests. This ranking holds \vrSeenModelTopTwenty\% of its \vrSeenModelListings{} reports in its top 20\%, in line with the held-out tests (Table~\ref{tab:lookahead}, last row).

\noindent\textbf{Comparison with the baselines.}
\name works because it combines two kinds of evidence: the candidate's network and the DNS records that connect it to the seeds (\S\ref{sec:features}).
Using each of them will yield weaker results.
Table~\ref{tab:lookahead} and Fig.~\ref{fig:lookahead} compare \name with the baselines that use only one evidence (\S\ref{sec:lookahead-design}).

{The \blockrank holds \vrPooledDensityTopTwenty\% of the pooled reports in its top 20\%. \name's top 20\% holds more. The difference is \vrPooledVsDensityTopTwenty{} points [\vrPooledVsDensityTopTwentyLow, \vrPooledVsDensityTopTwentyHigh], and it lies above zero in every held-out test. The \blockrank fails on the reported candidates that sit in /24 blocks with few or no seed addresses. It leaves \numPooledDensityBottomHalf\% of all reports in its bottom half (Fig.~\ref{fig:lookahead}), and only the DNS links of these candidates bring them forward in \name's ranking. At the very top the two orderings are closer. In two of the four held-out tests, and in the confirmation at \Tzero, the top 5\% of the two orderings cannot be told apart. The seed addresses in the /24 block are thus a good guide to the most obvious leads, and the DNS links add the rest.

The DNS links alone are not enough either. The second baseline, DNS only, holds \vrPooledDnsOnlyTopTwenty\% of the pooled reports in its top 20\%. In the April 2026 held-out test, \name is close to DNS only. In the October 2025, January 2026 and July 2026 held-out tests, \name is better than DNS only. Neither the \blockrank nor DNS only reaches the \vrPooledModelTopTwenty\% that \name reaches by combining the candidate's network and the DNS links.

\input{tables/tab_ablation}

\noindent\textbf{Ablation of feature groups.}\label{sec:res-baselines}
Table~\ref{tab:ablation} shows which parts of the evidence matter most, by removing a few related features at a time and repeating the four held-out tests. The recency of the DNS link matters most. Without it, the top-20\% share drops by 14 points. Next come the attributes of the linked seeds, such as their families and feeds, and the seed IPs in the /24 block, each worth 10 to 12 points. Network type matters less, and the number of domains an address serves adds almost nothing. The strongest leads are addresses that a seed linked to recently and that sit near seed addresses. Agreement between the two expansion routes also helps. Candidates that both routes reach were reported \raRouteBothPerThousand{} times per 1{,}000, against \raRouteAPerThousand{} for those reached by Pipeline~A alone.

\input{tables/tab_vt_bands}

\noindent\textbf{Validation with VirusTotal.}
\label{sec:res-vt}
\zt{I didn't touch the virustotal part yet as I'm not sure which one to keep}
\jamirevise{
We use VirusTotal to provide additional support that the ranking of \name is correlated with the malware evidence that VirusTotal shows for a candidate.
\miii{This first phrase is not proper: VT does not "agree with tests". Maybe say: "We use VirusTotal to provide additional support that the prioritization is correlated with the probability that VirusTotal will validate that a candidate is indeed a C2 server".}\jami{revised the first sentence}
The higher \name ranks a candidate, the more often VirusTotal shows malware evidence for the candidate (Table~\ref{tab:vtbands}). In the top 5\% of the ranking, the rate of C2-family evidence is \vrPooledFamilyTopRate\% and the rate of engine flags is \vrPooledEngineTopRate\%, against \vrPooledFamilyBottomRate\% and \vrPooledEngineBottomRate\% in the bottom half. Both rates fall from band to band, with one exception for C2-family evidence in the bottom half. We fixed the comparison of the top 5\% with the bottom half before sending any query, and the difference in C2-family evidence holds in each of the two samples, with \vrFamilyDifference{} points [\vrFamilyDifferenceLow, \vrFamilyDifferenceHigh] and \vrReplicationFamilyDifference{} points [\vrReplicationFamilyDifferenceLow, \vrReplicationFamilyDifferenceHigh]. \jamirevise{For more than half of the sampled addresses}, we already held VirusTotal responses from before this study. With only the \jamirevise{\vsAllDrawnQueried{}} addresses that we queried for this study, the difference narrows to \vsQueriedPooledFamilyDifference{} points [\vsQueriedPooledFamilyDifferenceLow, \vsQueriedPooledFamilyDifferenceHigh] and stays above zero. Two reference groups show what these rates mean. Popular websites show C2-family evidence on \vrPopularFamilyRate\% of the addresses. The candidates that the feed reported as C2 show C2-family evidence on \vrKnownFamilyRate\%, and on \vrKnownFamilyBeforeRate\% before the report. The candidates at the top of the ranking are therefore close to reported C2 addresses \jamirevise{on C2-family evidence} and far from popular websites.}

\miok{We see that both the held-out tests and VirusTotal provide indirect support for our C2 server prioritization. New C2 servers that are identified by \jamirevise{the feed} and VirusTotal  are more likely to be candidates that are highly ranked in our prioritization.
As we mentioned earlier, VirusTotal is not considered as part of the threat feeds as we use it for validation purposes.
}
\miii{Check my rephrasing above}

\subsection{Microbenchmarks}
\label{sec:res-micro}

\noindent\textbf{Effectiveness of learning model.}
We chose boosted trees as the model of \name before running any held-out test (\S\ref{sec:training}).
After the tests, we compare the boosted trees with two other models, logistic regression and LambdaMART. Both use the same 17 features as \name, and we repeat the four held-out tests with each of them. 
These two answer the question of whether a simpler model or a model trained for ranking would do better.

For logistic regression, which is simpler than boosted trees, it stays below \name on both metrics.
Its top-20\% share is \mcLogisticTopTwenty\% against \vrPooledModelTopTwenty\% for \name, and its AUC is \mcLogisticAuc{} against \vrPooledModelAuc.
For LambdaMART~\cite{burges2010ranknet}, which is also boosted trees but is trained directly for ranking, it ranks the candidates about as well as \name. Its top-20\% share is \mcLambdaMartTopTwenty\% and its AUC is \mcLambdaMartAuc, and the 95\% intervals of both differences from \name include zero. These results support the choice of boosted trees for \name.


\noindent\textbf{Bounds of the expansion.}\label{sec:res-bounds}
\name bounds the expansion with three parameters (\S\ref{sec:bounds}), and we check whether the results depend on the chosen values. We change one bound at a time and repeat the four held-out tests \jamirevise{for (a) and (b)}. (a) We change the time window from 90 days to 30 and to 180 days. (b) We halve and double the two limits on shared addresses, which are 50 domains for a seed address and 4,920 domains for a candidate address. (c) \jamirevise{At \Tzero, we} add a second round to the single round of \name.

We observe the following. (a) A window of 30 days removes about a sixth of the candidates and a ninth of the reports. A window of 180 days adds about a seventh more candidates but few more reports. (b) Halving or doubling the limits on shared addresses changes the candidates and the reports by less than 2\%. In (a) and (b), the top-20\% share stays between \raBoundsTopTwentyLowest\% and \raBoundsTopTwentyHighest\%, against \vrPooledModelTopTwenty\% with the original bounds. (c) A second round adds \raSecondRoundAddresses{} addresses, but a second-round address has no direct DNS link to a seed. The only link runs through another unreported address. \jamirevise{In the four weeks after \Tzero, the feed} also reported these addresses at little more than half the rate of the candidates\jamirevise{, which is consistent with stopping after one round}. These observations support the original bounds.

%% file: tables/tab_lookahead.tex
\begin{table}[t]
\centering
\footnotesize

\caption{Held-out test results at four cutoffs. Reports counts the candidates that the feed first reported as C2 in the 90 days after the cutoff. Top 5\% and Top 20\% give the per cent of these reports in that part of a ranking, with 95\% intervals in brackets. In every test, the top 20\% of \name's ranking holds more of the reports than the \blockrank{} and DNS only. The last row is the confirmation at \Tzero. 
}

\label{tab:lookahead}
\setlength{\tabcolsep}{2.8pt}
\begin{tabular}{@{}lrlrlrr@{}}
\toprule
 & & AUC & Top 5\% & \multicolumn{3}{c}{Top 20\%} \\
\cmidrule(lr){3-3}\cmidrule(lr){4-4}\cmidrule(l){5-7}
Cutoff & Reports & \name & \name & \name & \makecell[r]{/24\\ranking} & DNS only \\  
\midrule
Oct 2025 & \vrFirstModelListings & \vrFirstModelAuc{} [\vrFirstModelAucLow, \vrFirstModelAucHigh] & \vrFirstModelTopFive & \vrFirstModelTopTwenty{} [\vrFirstModelTopTwentyLow, \vrFirstModelTopTwentyHigh] & \vrFirstDensityTopTwenty & \vrFirstDnsOnlyTopTwenty \\
Jan 2026 & \vrSecondModelListings & \vrSecondModelAuc{} [\vrSecondModelAucLow, \vrSecondModelAucHigh] & \vrSecondModelTopFive & \vrSecondModelTopTwenty{} [\vrSecondModelTopTwentyLow, \vrSecondModelTopTwentyHigh] & \vrSecondDensityTopTwenty & \vrSecondDnsOnlyTopTwenty \\
Apr 2026 & \vrThirdModelListings & \vrThirdModelAuc{} [\vrThirdModelAucLow, \vrThirdModelAucHigh] & \vrThirdModelTopFive & \vrThirdModelTopTwenty{} [\vrThirdModelTopTwentyLow, \vrThirdModelTopTwentyHigh] & \vrThirdDensityTopTwenty & \vrThirdDnsOnlyTopTwenty \\
Jul 2026 & \vrFourthModelListings & \vrFourthModelAuc{} [\vrFourthModelAucLow, \vrFourthModelAucHigh] & \vrFourthModelTopFive & \vrFourthModelTopTwenty{} [\vrFourthModelTopTwentyLow, \vrFourthModelTopTwentyHigh] & \vrFourthDensityTopTwenty & \vrFourthDnsOnlyTopTwenty \\
\midrule
Pooled & \vrPooledModelListings & \vrPooledModelAuc{} [\vrPooledModelAucLow, \vrPooledModelAucHigh] & \vrPooledModelTopFive & \vrPooledModelTopTwenty{} [\vrPooledModelTopTwentyLow, \vrPooledModelTopTwentyHigh] & \vrPooledDensityTopTwenty & \vrPooledDnsOnlyTopTwenty \\
\midrule
\Tzero, 4 weeks & \vrSeenModelListings & \vrSeenModelAuc{} [\vrSeenModelAucLow, \vrSeenModelAucHigh] & \vrSeenModelTopFive & \vrSeenModelTopTwenty{} [\vrSeenModelTopTwentyLow, \vrSeenModelTopTwentyHigh] & \vrSeenDensityTopTwenty & \vrSeenDnsOnlyTopTwenty \\
\bottomrule
\end{tabular}
\end{table}

%% file: figures/fig_lookahead.tex
\begin{figure}[t]
\centering
\begin{tikzpicture}[
  lrthin/.style={draw=lrblue!45, line width=0.5pt},
  lrmodel/.style={draw=lrblue, line width=1.4pt},
  lrdns/.style={draw=lrgreen, line width=1.0pt, dash pattern=on 4pt off 1.5pt on 1pt off 1.5pt},
  lrslash/.style={draw=lrorange, line width=1.0pt, dash pattern=on 3pt off 2pt},
  lrrandom/.style={draw=black!45, line width=0.8pt, dotted}]
  \definecolor{lrblue}{HTML}{1F5FA8}\definecolor{lrorange}{HTML}{C25400}\definecolor{lrgreen}{HTML}{2E7D32}
  \draw[black!12] (0,0.000) -- (5.750,0.000);
  \node[left, font=\scriptsize] at (0,0.000) {0};
  \draw[black!12] (0,1.125) -- (5.750,1.125);
  \node[left, font=\scriptsize] at (0,1.125) {25};
  \draw[black!12] (0,2.250) -- (5.750,2.250);
  \node[left, font=\scriptsize] at (0,2.250) {50};
  \draw[black!12] (0,3.375) -- (5.750,3.375);
  \node[left, font=\scriptsize] at (0,3.375) {75};
  \draw[black!12] (0,4.500) -- (5.750,4.500);
  \node[left, font=\scriptsize] at (0,4.500) {100};
  \draw[black!60] (0.000,0) -- (0.000,-0.08) node[below, font=\scriptsize] {0};
  \draw[black!60] (0.575,0) -- (0.575,-0.08) node[below, font=\scriptsize] {5};
  \draw[black!60] (1.150,0) -- (1.150,-0.08) node[below, font=\scriptsize] {10};
  \draw[black!60] (2.300,0) -- (2.300,-0.08) node[below, font=\scriptsize] {20};
  \draw[black!60] (3.450,0) -- (3.450,-0.08) node[below, font=\scriptsize] {30};
  \draw[black!60] (4.600,0) -- (4.600,-0.08) node[below, font=\scriptsize] {40};
  \draw[black!60] (5.750,0) -- (5.750,-0.08) node[below, font=\scriptsize] {50};
  \draw[black!60] (0,0) -- (5.750,0);
  \draw[black!60] (0,0) -- (0,4.500);
  \draw[lrthin] (0.000,0.000) -- (0.575,2.187) -- (1.150,3.322) -- (2.300,3.995) -- (3.450,4.079) -- (4.600,4.206) -- (5.750,4.290);
  \draw[lrthin] (0.000,0.000) -- (0.575,1.674) -- (1.150,2.930) -- (2.300,4.186) -- (3.450,4.186) -- (4.600,4.291) -- (5.750,4.395);
  \draw[lrthin] (0.000,0.000) -- (0.575,1.527) -- (1.150,2.089) -- (2.300,3.295) -- (3.450,3.938) -- (4.600,4.179) -- (5.750,4.339);
  \draw[lrthin] (0.000,0.000) -- (0.575,1.620) -- (1.150,2.925) -- (2.300,3.825) -- (3.450,4.140) -- (4.600,4.230) -- (5.750,4.320);
  \draw[lrrandom] (0.000,0.000) -- (0.575,0.382) -- (1.150,0.618) -- (2.300,1.103) -- (3.450,1.471) -- (4.600,1.824) -- (5.750,2.250);
  \draw[lrdns] (0.000,0.000) -- (0.575,1.118) -- (1.150,2.059) -- (2.300,2.882) -- (3.450,3.412) -- (4.600,3.735) -- (5.750,3.985);
  \draw[lrslash] (0.000,0.000) -- (0.575,1.147) -- (1.150,1.706) -- (2.300,2.676) -- (3.450,3.324) -- (4.600,3.588) -- (5.750,3.691);
  \draw[lrmodel] (0.000,0.000) -- (0.575,1.809) -- (1.150,2.912) -- (2.300,3.838) -- (3.450,4.088) -- (4.600,4.221) -- (5.750,4.324);
  \fill[lrblue] (0.575,1.809) circle (1.3pt);
  \fill[lrblue] (1.150,2.912) circle (1.3pt);
  \fill[lrblue] (2.300,3.838) circle (1.3pt);
  \fill[lrblue] (3.450,4.088) circle (1.3pt);
  \fill[lrblue] (4.600,4.221) circle (1.3pt);
  \fill[lrblue] (5.750,4.324) circle (1.3pt);
  \node[font=\footnotesize] at (2.875,-0.75) {Top $k$\% of the ranking checked};
  \node[font=\footnotesize, rotate=90] at (-0.85,2.250) {Reports found (\%)};
  \draw[lrmodel] (6.10,4.30) -- (6.70,4.30) node[right, font=\scriptsize, text=black] {\name, four tests pooled};
  \draw[lrthin] (6.10,3.88) -- (6.70,3.88) node[right, font=\scriptsize, text=black] {\name, each test};
  \draw[lrdns] (6.10,3.46) -- (6.70,3.46) node[right, font=\scriptsize, text=black] {DNS only, pooled};
  \draw[lrslash] (6.10,3.04) -- (6.70,3.04) node[right, font=\scriptsize, text=black] {\blockrank, pooled};
  \draw[lrrandom] (6.10,2.62) -- (6.70,2.62) node[right, font=\scriptsize, text=black] {Random order, pooled};
\end{tikzpicture}
\caption{Share of the reports that a defender finds by examining the top $k$\% of each ranking, pooled over the four held-out tests. A curve that rises faster finds the reports earlier. \name finds most of the reports within its top 20\%, and the \blockrank{} and DNS only rise more slowly.}
\label{fig:lookahead}
\end{figure}
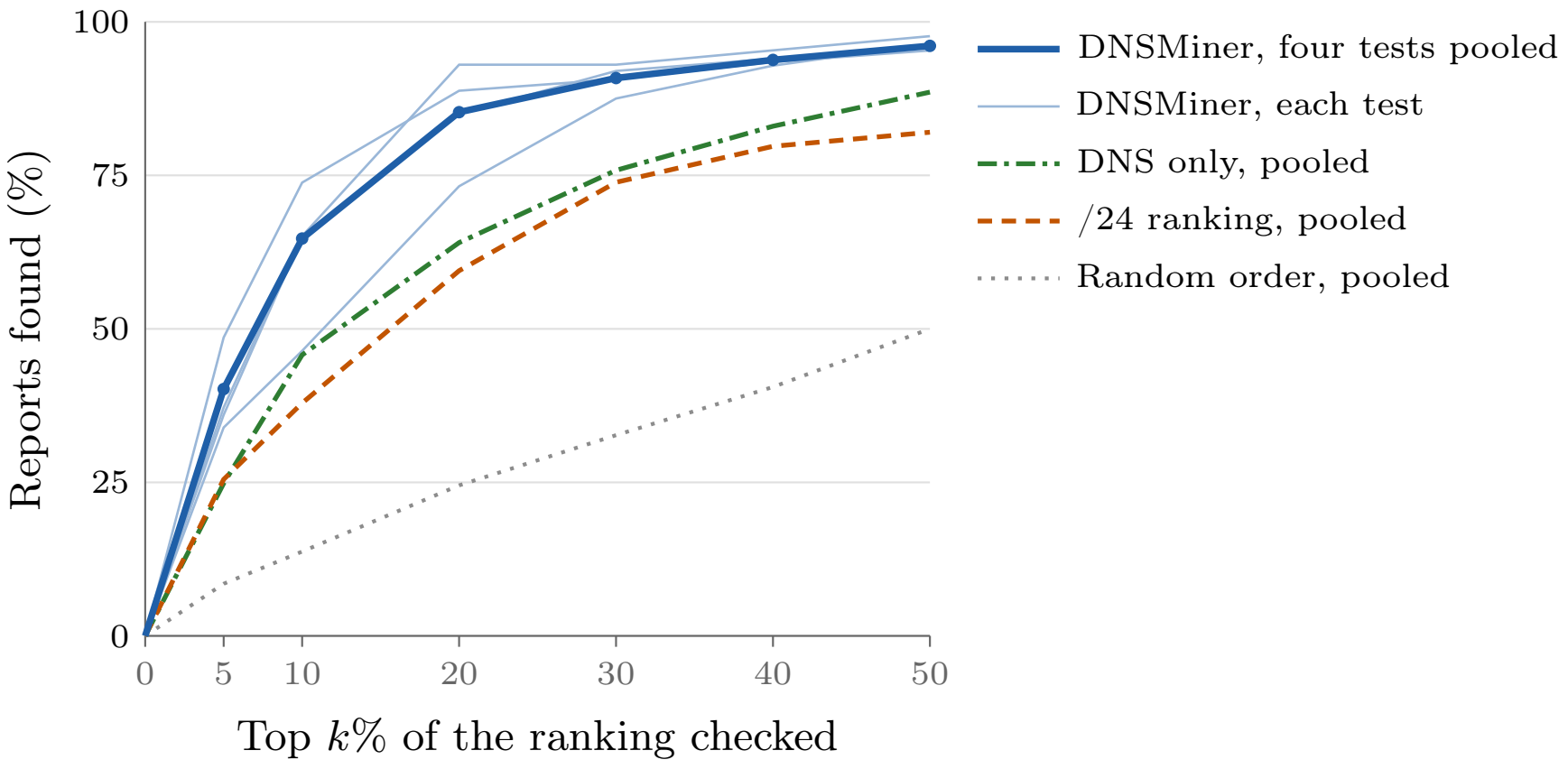

%% file: tables/tab_ablation.tex
\begin{table}[t]
\centering
\footnotesize
\caption{Feature ablation over the four held-out tests. \name uses 17 features (Table~\ref{tab:features}). Each row below the first removes a few related features, keeps all the others, and refits the model. Change is the difference in the top-20\% share from \name with all features, in percentage points. Removing the recency of the DNS links costs the most, and removing the number of domains on the address costs almost nothing.}
\label{tab:ablation}
\setlength{\tabcolsep}{8pt}
\begin{tabular}{@{}lrrr@{}}
\toprule
Model & AUC & Top 20\% (\%) & Change \\
\midrule
\name, all features & \vrPooledModelAuc & \vrPooledModelTopTwenty & \\
\midrule
Without the recency of the DNS links & 0.839 & 71.2 & $\raWithoutRecencyTopTwentyChange$ \\
Without the attributes of the linked seeds & 0.854 & 72.9 & $\raWithoutSeedAttributesTopTwentyChange$ \\
Without the seed IPs in the /24 & 0.854 & 74.8 & $\raWithoutSlashTopTwentyChange$ \\
Without the network type & 0.873 & 79.7 & $\raWithoutNetworkTopTwentyChange$ \\
Without the number of domains on the address & 0.886 & 84.0 & $\raWithoutDomainCountsTopTwentyChange$ \\
\bottomrule
\end{tabular}
\end{table}

%% file: tables/tab_vt_bands.tex
\begin{table}[t]
\centering
\small
\caption{VirusTotal evidence by rank band at \Tzero. We draw \vrPooledDrawnPerBand{} addresses at random from each band. Each rate is the per cent of addresses that show the label, with a 95\% interval in brackets. The engine-flags rate is over the sampled addresses. The C2-family rate is over the addresses that this label can judge, between \vrPooledFamilyBandThreeKnown{} and \vrPooledFamilyBottomKnown{} per band\jamirevise{, \vrKnownFamilyKnown{} of the \vrKnownCTwoAddresses{} reported C2 addresses and \vrPopularFamilyKnown{} of the \vrPopularAddresses{} popular websites}, because it needs the list of files that contacted an address. All candidates weights the bands by their size, and the last two rows are reference groups. Among the bands, both labels are most frequent in the top 5\%.}
\label{tab:vtbands}
\setlength{\tabcolsep}{6pt}
\begin{tabular}{@{}lrrll@{}}
\toprule
Band & Band size & Sampled & C2-family evidence & Engine flags \\
\midrule
0--5\% & \vsTopCandidates & \vsTopAddresses & \vrPooledFamilyTopRate{} [\vrPooledFamilyTopLow, \vrPooledFamilyTopHigh] & \vrPooledEngineTopRate{} [\vrPooledEngineTopLow, \vrPooledEngineTopHigh] \\
5--10\% & \vsBandTwoCandidates & \vsBandTwoAddresses & \vrPooledFamilyBandTwoRate{} [\vrPooledFamilyBandTwoLow, \vrPooledFamilyBandTwoHigh] & \vrPooledEngineBandTwoRate{} [\vrPooledEngineBandTwoLow, \vrPooledEngineBandTwoHigh] \\
10--20\% & \vsBandThreeCandidates & \vsBandThreeAddresses & \vrPooledFamilyBandThreeRate{} [\vrPooledFamilyBandThreeLow, \vrPooledFamilyBandThreeHigh] & \vrPooledEngineBandThreeRate{} [\vrPooledEngineBandThreeLow, \vrPooledEngineBandThreeHigh] \\
20--30\% & \vsBandFourCandidates & \vsBandFourAddresses & \vrPooledFamilyBandFourRate{} [\vrPooledFamilyBandFourLow, \vrPooledFamilyBandFourHigh] & \vrPooledEngineBandFourRate{} [\vrPooledEngineBandFourLow, \vrPooledEngineBandFourHigh] \\
30--40\% & \vsBandFiveCandidates & \vsBandFiveAddresses & \vrPooledFamilyBandFiveRate{} [\vrPooledFamilyBandFiveLow, \vrPooledFamilyBandFiveHigh] & \vrPooledEngineBandFiveRate{} [\vrPooledEngineBandFiveLow, \vrPooledEngineBandFiveHigh] \\
40--50\% & \vsBandSixCandidates & \vsBandSixAddresses & \vrPooledFamilyBandSixRate{} [\vrPooledFamilyBandSixLow, \vrPooledFamilyBandSixHigh] & \vrPooledEngineBandSixRate{} [\vrPooledEngineBandSixLow, \vrPooledEngineBandSixHigh] \\
50--100\% & \vsBottomCandidates & \vsBottomAddresses & \vrPooledFamilyBottomRate{} [\vrPooledFamilyBottomLow, \vrPooledFamilyBottomHigh] & \vrPooledEngineBottomRate{} [\vrPooledEngineBottomLow, \vrPooledEngineBottomHigh] \\
\midrule
All candidates & \vsAllDrawnCandidates & \vsAllDrawnAddresses & \vrPooledFamilyAllCandidates & \vrPooledEngineAllCandidates \\
\midrule
Reported C2 & & \vrKnownCTwoAddresses & \vrKnownFamilyRate{} [\vrKnownFamilyLow, \vrKnownFamilyHigh] & \vrKnownEngineRate{} [\vrKnownEngineLow, \vrKnownEngineHigh] \\
Popular websites & & \vrPopularAddresses & \vrPopularFamilyRate{} [\vrPopularFamilyLow, \vrPopularFamilyHigh] & \vrPopularEngineRate{} [\vrPopularEngineLow, \vrPopularEngineHigh] \\
\bottomrule
\end{tabular}
\end{table}

%% file: sections/07-discussion.tex
\section{Discussion}
\label{sec:discussion}

{\bf Practical impact and use.}
\name provides  a continuous and cost-effective  source of C2 candidates to security defenders.
In its current implementation, \name synthesizes  public threat feeds and DNS lookups with relatively low cost. The data collection is continuous, which ensures freshness. 
The output is a ranked list of candidate C2 servers with the associated confidence score. This information is readily available to: (a)   network administrators, who can incorporate it in blocklists and firewalls, and (b) security practitioners who can conduct active probing and model C2 server behaviors.


{\bf How does \name fit in the cyber ecosystem?}
We see \name as a complementary capability that can inform other efforts. 
First, our approach can complement other C2 server identification efforts. Focusing on the domain-based C2 addressing, our approach detects C2 servers that other approaches may have difficulty identifying.
The fact that we find a large number of unreported C2 servers speaks to the value that our approach brings.
Second, the identified C2 servers can enable: (a) research studies that want to probe and monitor C2 servers, and (b) security efforts that want to isolate the damage of botnets. Ultimately,  identifying C2 servers is the first step in mitigating and neutralizing botnets.

{\bf How can we improve the approach further?} We have shown the value that our method and, more generally, a DNS-expansion C2 discovery  approach, can bring. At the same time, our work could benefit from:
(a) access to more malicious domains,
(b) an evaluation capability that could verify if a given IP address is a C2 server.
The latter could help with the evaluation of our results, and it could be partly addressed by active probing methods that engage with C2 servers~\cite{davanian2024c2miner,xu2014autoprobe,davanian2022malnet}. 
\miok{However, note that active probing is a challenging and expensive task\footnote
     {First, it requires either malware activation or the playback of the appropriate communication packets between bot and C2 server.
    However, we need to do this for {\bf each malware family}  that we want to explore and there are reportedly hundreds of malware families with different communication protocols.
    Second, even if we know which IP to target, exploring the appropriate port is also a challenge, which increases the computational cost. 
    }   
}

{\bf Are our datasets and results representative?} 
This is the typical concern for any security measurement or deployment study, which is inherently difficult to answer. 
As presented, we have seen that our method strives to be expansive and exhaustive:
(a) we collect  recently-reported malicious information, 
(b) we combine information from a plurality of sources,
and (c) we conduct our own active domain look-ups.
Having said that, the C2 servers that we find are influenced by the effectiveness of our sources, namely the way they collect their information. 

\miii{ TODO if we have space and time}  
\mim{\bf False positives and low confidence score. Mimon's points are great but we should add them with a thoughtful "response" or a claim that it is too difficult to resolve: if we list them as problems it weakens our case.}
\mim{There might be other reviewer-concerns (although we have clarified in the previous sections, it's always good to discuss here if there is space"): a) Does the candidate C2 server set hold FP such as Sinkholes, legally hijacked/taken-over IPs, etc. Note: 'your botnet is my botnet' re-registered a known C2 domain with a new IP and hijacked the botnet; b) What are our comments on the C2 candidates with low-confidence score?}\jami{Some ideas, (a) False positives: we remove the ones we can recognize, namely CDN edges, large front ends, known sinkholes and DNS links outside the 90-day window (\S\ref{sec:bounds}). An unlisted sinkhole can remain, because DNS cannot tell it from a C2 server, but it still points to infected machines. We give no false-positive rate, because no source confirms that an address is not a C2 server. (b) Low scores: we rank and do not drop. A low score means weaker evidence, not a benign address.}

{\bf Can hackers evade our approach?}
Our method leverages malicious domains from established professional platforms.
Once these domains are identified, evasion becomes rather hard: we can identify the resolved IP addresses by considering both live (active) and archived (passive) information. One can consider that hackers can try to have many short-lived domain names, and iterate through C2 server addresses quickly. However, both these things come at a cost: obtaining domain names, and being forced to establish and manage many C2 servers.
Overall, security is an arms race and 
we believe that  {\bf a security approach is successful, when hackers are forced to change their behavior}.

%% file: sections/08-related.tex
\section{Related Work}
\label{sec:related}

Overall, most previous efforts differ from our work by at least one of the following features: (a) exhaustiveness of data used,  (b) scale in terms of number of domains used,
(c)  recursiveness in terms of going from domain to IP and back to domain again, and  (d) providing a  confidence score for a suspicious IP address.


We group prior work into the three main categories and we also discuss how the efforts in each group differ from our work.

\noindent
{\bf a. DNS expansion of malicious domains.}
Several works use DNS-lookup of malicious domains, but in most cases, their focus is different than ours.
\miok{
One of the earliest studies ~\cite{nadji2013beheading} develop strategies for taking down a botnet and they use DNS lookups  as part of their approach. 
A key difference is the scale and the intention. They study 45 botnets, one botnet at a time, to take each botnet down. We start from hundreds of thousands of reported C2 domains and IP addresses of 272 malware families at once, to find and rank unreported candidate C2 IP addresses. }

Another early effort from the same year develops a formal notation for  security indicator expansion, but does not implement the method nor conduct any experiments~\cite{spring2013expansion}. An other effort analyzes Android malware binaries, and models the interacting IP addresses and URLs using graphs~\cite{karbab2018togather} without distinguishing and focusing on C2 servers. A recent effort follows passive DNS archives to reveal the malware infrastructure
but it focuses, reports and studies malicious domains and not C2 servers and IP addresses~\cite{deniz2025mantis}.

These efforts typically focus on analyzing domains, focus on the method of DNS expansion, and do not have the large scale scope that we have. Furthermore, none of them provides a confidence score for each candidate C2 server.

\noindent
{\bf b. Detection of malicious domains.}
Another category of efforts focuses on a complementary but different problem: how can we determine if a domain name is malicious?
Most of these efforts use \miok{the name of the domain}, and the DNS resolution history of a domain, namely which clients send DNS queries for the domain and how often.
First, several works develop a reputation  score for a domain from its name and its DNS history~\cite{antonakakis2010notos,bilge2014exposure}.
Second, some other efforts develop graph-based approaches that capture the relationship among domains, querying clients, and IP addresses~\cite{rahbarinia2015segugio,manadhata2014graph}.
Finally, some other studies attempt to predict which domains will eventually become
malicious and subsequently blocklisted~\cite{chiba2017domainprofiler,kumarasinghe2024blocklistforecast}. Note that these efforts focus on classifying domains and several use an expanded definition of malicious domain to include  spam and phishing websites.

\noindent
{\bf c. Identification of malicious IP addresses from network-level data.}
Another category of efforts identifies malicious IP addresses using active probing, analyzing network traffic, and the reputation of the address. 
An early effort introduces active probing for
finding C2 servers, essentially pretending to be a bot that wants to connect~\cite{xu2014autoprobe, nappa2014cyberprobe}. 
A previous effort scans the whole IPv4 address space and records the services that each IP address runs, without considering whether the address is malicious~\cite{durumeric2015censys, shodan}.
Some recent efforts use TLS fingerprints to identify the servers of known malware, but they rely on active probing  of each server~\cite{jarm,papadogiannaki2023pumpjarm}.
More recent works, activate malware binaries and redirect their packets to engage with live C2 servers~\cite{davanian2022malnet, davanian2024c2miner}.
An earlier effort studies the  infrastructure and methods that hackers use to obtain and host their C2 servers and bots~\cite{lever2017lustrum}.  Another effort shows that
some autonomous systems provide {\em bulletproof hosting}, namely they allow malicious activities from their infrastructure~\cite{konte2015aswatch}.
Other works show that malicious addresses exhibit locality in the network space ~\cite{collins2007uncleanliness,moura2014badneighborhoods} and this locality, along with other features, can be used to estimate the likelihood of an address being or becoming malicious~\cite{niakanlahiji2017zeroday}. 

Though complementary, these efforts are significantly different than our work, as they focus on network level interactions and not DNS-lookup information. 



\miii{I don't understand what the below pragraph is trying to say. Let's specify its goal first.
1) If we focus on assessing threatfeeds let's say so and possibly bring up in Background, to list also the fees that we are using. 2) it could be here too, but let's frame it properly. As is now, there is TOO much of what we do and how we evaluate, that's not the place. I would recommend: we list (a) C2/malicious domain feeds, (b) C2/malicious IP feeds, (c)  DNS archives and (d) IP archives (reputation and liveliness).}\jami{revised the following paragrpah}

\paragraph{Threat feeds and data archives.}

\jamirevise{Finally, we list the public data sources that efforts in this area, including ours, rely on (\S\ref{sec:data}). (a) \emph{Feeds of C2 and malicious domains}, such as ThreatFox~\cite{threatfox} and AlienVault OTX. (b) \emph{Feeds of C2 and malicious IP addresses}, such as ThreatFox and Feodo Tracker. (c) \emph{DNS archives}, such as the passive-DNS services of Mnemonic, DNSDB and CIRCL~\cite{dnsdb}. (d) \emph{IP address archives}, which give the reputation of an IP address, such as VirusTotal~\cite{virustotalapi}, or its liveliness, such as Censys~\cite{durumeric2015censys}. Several efforts assess threat feeds and find incomplete coverage, little overlap and aging entries~\cite{kuhrer2014paint,li2019tealeaves,tostes2023shelflife,bouwman2020cup,griffioen2020quality}, and that feeds report only a minority of the known C2 servers~\cite{c2store,davanian2022malnet}.}

%% file: sections/09-conclusion.tex
\section{Conclusion}
\label{sec:conclusion}

We present \name in this paper, which is a systematic evaluation of domain-expansion with the goal to  maximize the number of C2 servers that we can identify starting from malicious domain names.
First, we collect and combine most known C2 server information including both malicious domains and IP addresses. Second, we develop a systematic approach to explore malicious domains and we identify the associated IP addresses using both active DNS-lookup querying  and historical information. The method has dual capability by going from: (a) reported domains to associated IP addresses, and (b) from reported IP addresses to malicious domains, which are then explored further recursively. Third, we develop a ranking approach
that provides our confidence for each identified C2 server. 

We show that our method provides new and relatively reliable C2 candidates.
First, our collection phase yields
\numSeedDomains{} malicious domains and \numSeedIPsLabelled{} IP addresses. 
Second, our expansion method  identifies \numExpandedTotal{} IP addresses, with \numCandidates{} previously unreported by any threat feed, which, after filtering, we obtain   \vrTzeroCandidates{} unreported IP addresses as likely C2 servers.
\miok{
Finally, we  provide evidence that our identification and prioritization are accurate and effective.
\newline
We believe that our work provides an additional weapon in our efforts to identify and mitigate botnets. Exploring domain names with our approach, we can help us identify previously unreported  C2 servers.}

%% file: sections/A-ethics.tex
\section{Ethics}
\label{app:ethics}

We adhere to best practices of ethical research. 
\jamirevise{We only send DNS queries. Our resolvers look up the seed domains and the reverse-DNS (PTR) names of IP addresses with standard DNS queries, as any DNS client does. We never send a packet to a candidate IP address, so we do not scan or probe any server. We never activate malware, and as a result we do not run the risk of harming systems or people.}

\jamirevise{All other data come from existing sources. The threat feeds are public lists. The passive-DNS providers supplied historical DNS records, which hold DNS answers and no information about the users who sent the queries. For validation, we query VirusTotal for IP addresses only.}
\miii{WHat is pre-To and why is this important to mention here?} \jami{removed}

\miii{I don't understand what the next paragraph tries to say: start with a heading. But I am not sure: is this for what we will share?}\jami{revised}

\paragraph{Use of generative AI.}
The authors wrote the complete draft of this paper. A generative AI assistant was then used only to polish its language. The research questions, study design, data collection, analyses, interpretation of the results, and conclusions are the authors' own; the authors reviewed every suggested change and take full responsibility for the content.

%% file: sections/B-cdn.tex
\section{CDN networks.}
\label{app:cdn}
We treat as CDN edges the addresses in the published Cloudflare, Fastly and CloudFront prefixes, and in the networks of Cloudflare (AS13335, AS209242), Akamai (AS12222, AS16625, AS18717, AS20940, AS21342, AS34164, AS35994, AS213120), Fastly (AS54113), Imperva Incapsula (AS19551), Sucuri (AS30148), DDoS-Guard (AS49612, AS57724, AS262254), Qrator (AS200449), CDN77 (AS60068), Edgio (AS15133, AS22822), StackPath/Highwinds (AS12989, AS20446) and BunnyCDN (AS200325). The list carries no date and is the same at every snapshot date (\S\ref{sec:discussion}).

%% file: sections/C-expansion-bounds.tex
\section{Sensitivity to the Expansion Bounds}
\label{app:bounds}

\name sets three bounds on the expansion (\S\ref{sec:bounds}). (a) The time window is the number of days around a seed's report within which a passive-DNS record counts. (b) The fan-out caps are the largest number of domains on a seed address, and of addresses of a domain, that Pipeline~B follows. (c) The front-end threshold is the number of domains at which an address is removed as a front end. Table~\ref{tab:bounds} sets each bound lower and higher than in the paper, one at a time, and rebuilds the candidates and the ranking each time.

\input{tables/tab_bounds}

%% file: tables/tab_bounds.tex
\begin{table}[t]
\centering
\footnotesize
\caption{Sensitivity to the bounds of the expansion. Each row sets one bound to the value shown and rebuilds the candidates and the ranking. The value used in the paper is in bold. Candidates are counted at \Tzero, and Reports are the later reports that the candidates receive in the four held-out tests. The bounds change how many candidates the expansion reaches, and the top-20\% share stays between \raBoundsTopTwentyLowest\% and \raBoundsTopTwentyHighest\%.}
\label{tab:bounds}
\setlength{\tabcolsep}{8pt}
\begin{tabular}{@{}lrrr@{}}
\toprule
Bound and value & Candidates & Reports & Top 20\% (\%) \\
\midrule
\multicolumn{4}{@{}l}{\emph{Time window around a seed's report}} \\
\quad 30 days & \raBoundsWindowThirtyCandidates & \raBoundsWindowThirtyReports & \raBoundsWindowThirtyTopTwenty \\
\quad \textbf{90 days} & \textbf{\raBoundsRegisteredCandidates} & \textbf{\raBoundsRegisteredReports} & \textbf{\raBoundsRegisteredTopTwenty} \\
\quad 180 days & \raBoundsWindowOneEightyCandidates & \raBoundsWindowOneEightyReports & \raBoundsWindowOneEightyTopTwenty \\
\midrule
\multicolumn{4}{@{}l}{\emph{Fan-out caps, domains per address and addresses per domain}} \\
\quad 25 and 12 & \raBoundsFanoutHalfCandidates & \raBoundsFanoutHalfReports & \raBoundsFanoutHalfTopTwenty \\
\quad \textbf{50 and 25} & \textbf{\raBoundsRegisteredCandidates} & \textbf{\raBoundsRegisteredReports} & \textbf{\raBoundsRegisteredTopTwenty} \\
\quad 100 and 50 & \raBoundsFanoutDoubleCandidates & \raBoundsFanoutDoubleReports & \raBoundsFanoutDoubleTopTwenty \\
\midrule
\multicolumn{4}{@{}l}{\emph{Front-end threshold, domains served from one address}} \\
\quad 2{,}460 & \raBoundsFrontEndHalfCandidates & \raBoundsFrontEndHalfReports & \raBoundsFrontEndHalfTopTwenty \\
\quad \textbf{\numRevFrontEndThreshold} & \textbf{\raBoundsRegisteredCandidates} & \textbf{\raBoundsRegisteredReports} & \textbf{\raBoundsRegisteredTopTwenty} \\
\quad 9{,}840 & \raBoundsFrontEndDoubleCandidates & \raBoundsFrontEndDoubleReports & \raBoundsFrontEndDoubleTopTwenty \\
\bottomrule
\end{tabular}
\end{table}